\documentclass[aps,prl,reprint,superscriptaddress,longbibliography,floatfix,twocolumn,nofootinbib]{revtex4-2}
\usepackage[utf8]{inputenc}
\usepackage{amsmath,amssymb}
\usepackage[nopatch=footnote]{microtype}
\usepackage{amsthm}
\usepackage{graphicx}
\usepackage{tikz}
\usetikzlibrary{arrows.meta,plotmarks}
\definecolor{ink}{RGB}{25,60,98}
\definecolor{teal}{RGB}{0,96,105}
\usepackage[hidelinks,bookmarksopen=false,bookmarksnumbered=true]{hyperref}
\hypersetup{pdftitle={Self-Testing Dicke States from Two-Body Correlations},
 pdfauthor={Yunguang Han, Xingyuan Bu, and Yukun Wang}}
\theoremstyle{definition}
\newtheorem{theorem}{Theorem}
\newcommand{\ket}[1]{\lvert #1\rangle}
\newcommand{\bra}[1]{\langle #1\rvert}
\newcommand{\av}[1]{\langle #1\rangle}

\newcommand{\norm}[1]{\lVert #1\rVert}
\newcommand{\abs}[1]{\lvert #1\rvert}
\newcommand{\Dk}{\ket{D_n^k}}
\newcommand{\Dn}{\Dk\bra{D_n^k}}
\newcommand{\sx}{\sigma_x}
\newcommand{\sz}{\sigma_z}
\newcommand{\swap}{\operatorname{SWAP}}
\newcommand{\Hex}{H_{\mathrm{ex}}}
\newcommand{\aux}{\mathrm{aux}}
\newcommand{\out}{\mathrm{out}}

\newcommand{\Fout}{F_{\out}}
\newcommand{\whD}{\widehat{\Delta}}
\newcommand{\sy}{\sigma_y}
\newcommand{\Fopt}{F_{\mathrm{opt}}}
\newcommand{\M}{\mathcal M}
\newcommand{\ea}{\varepsilon}
\newcommand{\SC}{s_{\mathrm c}}

\newcommand{\fref}[1]{Fig.~\ref{#1}}
\newcommand{\tref}[1]{Theorem~\ref{#1}}
\newcommand{\sref}[1]{Sec.~\ref{#1}}
\newcommand{\tn}[1]{\lVert #1\rVert_T}

\newcommand{\ps}{\ket{\psi}}
\newcommand{\E}{\mathcal E}
\newcommand{\Qb}{\overline Q}
\newcommand{\jj}{\sum_{j>1}}
\newcommand{\re}{\operatorname{Re}}
\newcommand{\id}{\mathrm{id}}
\newcommand{\Cex}{C_{\mathrm{ex}}}
\newcounter{letterheading}
\newcommand{\runhead}[1]{\par\stepcounter{letterheading}%
  \paragraph{#1.---}\leavevmode
  \pdfbookmark[1]{#1}{letter.\arabic{letterheading}}\ignorespaces}
\newcommand{\declaration}[1]{\paragraph{#1.---}}
\newcommand{\smref}[1]{Appendix~\ref{#1}}
\begin{document}
\setcounter{secnumdepth}{2}
\title{Self-Testing Dicke States from Two-Body Correlations}
\author{Yunguang Han}
\email{hanyunguang@nuaa.edu.cn}
\affiliation{College of Computer Science and Technology, Nanjing University of Aeronautics and Astronautics, Nanjing 211106, China}
\author{Xingyuan Bu}
\email{bxy171@nuaa.edu.cn}
\affiliation{College of Computer Science and Technology, Nanjing University of Aeronautics and Astronautics, Nanjing 211106, China}
\author{Yukun Wang}
\email{wykun06@gmail.com}
\affiliation{College of Artificial Intelligence, China University of Petroleum, Beijing 102249, China}

\begin{abstract}
How many particles must a correlation involve to certify an entire quantum many-body state without trusting the measurement devices? We show that two suffice for every entangled symmetric Dicke state of qubits, regardless of the system size or excitation number. At fixed excitation number, any two configurations can be connected by a sequence of pairwise exchanges. The challenge is to certify coherence along these exchanges when the measurements themselves are unknown. We achieve this by tilting a single measurement at one site and comparing exchanges that share this site. This fixes the relative phases throughout the entire superposition, even between configurations that differ at every site. Our self-test requires only two binary measurements per party and unconditional one- and two-body correlations. For three or more particles, the ideal measurement statistics admit a local hidden-variable model whenever the outcome of any one particle is ignored. Yet the pairwise correlations, taken together, certify global quantum coherence across arbitrarily many particles.
\end{abstract}
\maketitle

\runhead{Introduction}
The number of particles involved in quantum entanglement can far exceed the order of the correlations needed to detect it. Low-order correlations are particularly valuable in many-body experiments, where accessing high-order joint statistics can be challenging. The first two moments of collective spin, involving only one- and two-body correlations, can reveal multipartite entanglement~\cite{Toth2007,GuhneToth2009,Lucke2014}. Two-body witnesses~\cite{Shi2025} have revealed genuine four-photon entanglement in $W$ and two-excitation Dicke states~\cite{Wu2026}. In Bell experiments, one- and two-body correlations can rule out local models~\cite{Tura2014,Schmied2016} and bound the entanglement depth~\cite{Aloy2019}.  Can such correlations also uniquely identify the entire many-body state?

With trusted measurements, this question is closely related to the quantum marginal problem~\cite{Linden2002,ChenDawkins2013}. Tracing out a qubit of a Greenberger--Horne--Zeilinger state erases the relative phase between its components~\cite{Walck2008}. A symmetric Dicke state~\cite{Dicke1954,Prevedel2009}, by contrast, is uniquely determined among all states by its two-qubit marginals~\cite{Parashar2009,ChenJiWeiZeng2012}. Even its one- and two-body Pauli $X,Z$ correlations fix the excitation number and exchange symmetry. This characterization relies on the anticommutation of the local Pauli observables. Without this assumption, shared randomness alone can reproduce the same correlations.

In a Bell experiment~\cite{Brunner2014}, self-testing requires every quantum realization of the observed correlations to contain the target state up to local isometries~\cite{MayersYao2004,SupicBowles2020}. Two-body correlations can certify total spin zero~\cite{Frerot2021}, but this leaves an exponentially large singlet subspace. General self-tests of pure entangled states of qubits~\cite{Balanzo2026} and qudits~\cite{HanBu2026}, up to complex conjugation, leave the required correlation order open. Existing Dicke-state self-tests~\cite{Wu2014,Fadel2017,Supic2018} require joint statistics involving all parties, even with only two settings per party~\cite{Supic2018}, because they condition on the remaining outcomes to isolate an entangled pair.

Using only marginal information, Li \emph{et al.}~\cite{Li2018} obtained numerical fidelity bounds for three- and four-qubit \(W\) states from two- and three-body correlations, respectively. Bu \emph{et al.}~\cite{Bu2027} established an exact two-body self-test of the three-qubit \(W\) state with three binary settings per party. Whether two-body marginals suffice for arbitrarily many particles remains an open question~\cite{Li2018}.

We answer this question affirmatively for every entangled symmetric Dicke state, using only two binary measurements per party. The key observation is that the same exchange errors that quantify deviations from permutation symmetry also bound deviations from local anticommutation. This enables us to certify the state and the local measurement effects simultaneously from two observable constraints. We derive a sharp threshold for the tilt of a single measurement that coincides with the threshold for excluding local models under these constraints. For three or more parties, every proper subset admits a local model for its full ideal statistics under the tested measurement configurations. Yet the overlapping two-party marginals jointly certify global quantum coherence.
\runhead{From state properties to correlations}
The symmetric Dicke state with $k$ excitations on $n$ sites is
\[
 \Dk=\binom nk^{-1/2}\sum_{|\mathbf z|=k}\ket{\mathbf z},
\]
where $|\mathbf z|$ counts the ones in the binary string $\mathbf z$. Let \(K=\sum_i(I-\sigma_z^{(i)})/2\) count excitations. For \(1\leq k<n\), the Dicke state is uniquely determined, up to a global phase, by
\[
 K\ket{\phi}=k\ket{\phi},\qquad
 \mathrm{SWAP}_{1j}\ket{\phi}=\ket{\phi}\quad(j>1).
\]
The first condition fixes the excitation number. The second equates all amplitudes within this sector, since swaps with site 1 generate all permutations.

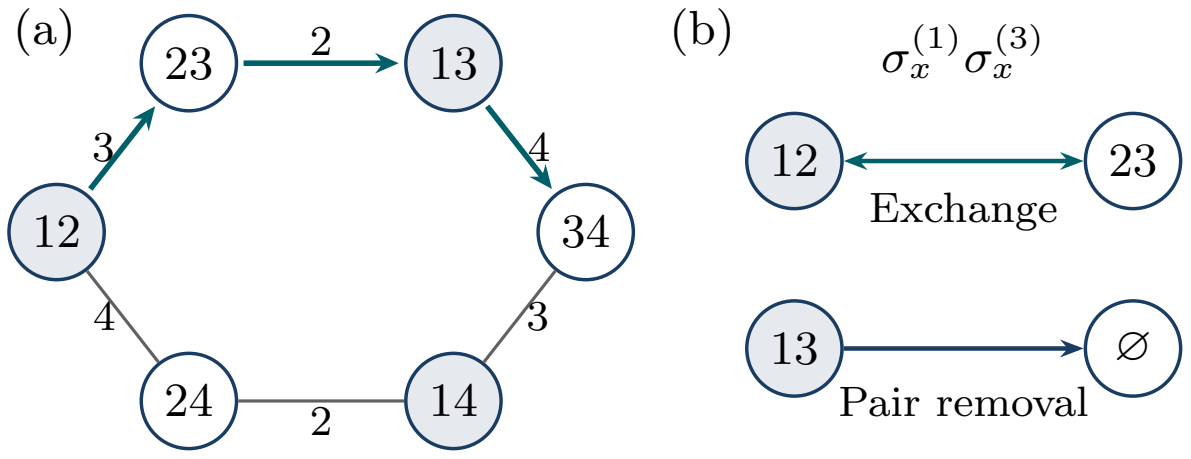
\begin{figure}[!b]
\centering
\begin{tikzpicture}[x=1cm,y=1cm,font=\small,
 occ/.style={circle,draw=ink,line width=.65pt,inner sep=0pt,minimum size=6.3mm,fill=ink!11},
 emp/.style={occ,fill=white},
 high/.style={draw=teal,line width=1.05pt,-{Stealth[length=1.55mm,width=1.34mm]},shorten >=1pt,shorten <=1pt},
 faint/.style={draw=black!62,line width=.6pt},
 lab/.style={font=\footnotesize,inner sep=1pt}]
\node at (-1.83,1.32) {(a)};
\foreach \v/\t/\styleletter in {12/180/occ,23/120/emp,13/60/occ,34/0/emp,14/-60/occ,24/-120/emp}{
 \node[\styleletter] (v\v) at ({1.75*cos(\t)},{1.29*sin(\t)}) {$\v$};}
\draw[high] (v12)--node[lab,left] {$3$}(v23);
\draw[high] (v23)--node[lab,above] {$2$}(v13);
\draw[high] (v13)--node[lab,right] {$4$}(v34);
\draw[faint] (v12)--node[lab,left] {$4$}(v24);
\draw[faint] (v24)--node[lab,below] {$2$}(v14);
\draw[faint] (v14)--node[lab,right] {$3$}(v34);
\node at (2.52,1.32) {(b)};
\node at (4.25,1.2) {$\sigma_x^{(1)}\sigma_x^{(3)}$};
\node[occ] (a) at (3.13,.47) {$12$};
\node[emp] (b) at (5.37,.47) {$23$};
\node[occ] (c) at (3.13,-.77) {$13$};
\node[emp] (d) at (5.37,-.77) {$\varnothing$};
\draw[{Stealth[length=1.55mm]}-{Stealth[length=1.55mm]},teal,line width=.85pt] (a)--(b);
\draw[-{Stealth[length=1.55mm]},ink,line width=.85pt] (c)--(d);
\node[font=\footnotesize] at (4.25,.14) {Exchange};
\node[font=\footnotesize] at (4.25,-1.12) {Pair removal};
\end{tikzpicture}
\caption{Coherence in $\ket{D_4^2}$. (a) Vertices list occupied sites. Shading marks occupation of site 1. An edge labeled $j$ exchanges sites 1 and $j$. Arrows trace a path from $12$ to $34$. All exchanges are reversible. (b) The same double flip can exchange an excitation or take a pair to the vacuum.}
\label{fig:exchange}
\end{figure}

In $\ket{D_4^2}$, for example, no two-body operator couples $12$ ($\ket{1100}$) directly to $34$ ($\ket{0011}$), yet the exchanges along $12\to23\to13\to34$ fix their relative phase [Fig.~\ref{fig:exchange}(a)].

Taking squared norms converts both vector conditions into tests involving only one- and two-body correlations for trusted Pauli measurements.

The first becomes,
$\av{( K-kI)^2}=0.$
Since $\sz^2=I$, expanding the square requires only
single-site averages and pairwise correlations of $\sz$.

For the second, since \((I-\mathrm{SWAP}_{1j})^2=2(I-\mathrm{SWAP}_{1j})\), it suffices to test for zero energy of
$\Hex=\sum_{j>1}(I-\swap_{1j})$,
obtained by retaining only swaps involving site 1 in Ref.~\cite{ChenJiWeiZeng2012}.
The double flip \(\sigma_x^{(1)}\sigma_x^{(j)}\) exchanges opposite occupations or changes the excitation number by two [Fig.~\ref{fig:exchange}(b)].
Only exchanges contribute at fixed \(k\).
Thus, for any $\ket{\psi}=\sum_{|\mathbf z|=k}\alpha_{\mathbf z}\ket{\mathbf z}$,
\[
\begin{aligned}
 \av{\Hex}
 &=\sum_{j>1}\left[
 \frac{1-\av{\sz^{(1)}\sz^{(j)}}}{2}
 -\av{\sx^{(1)}\sx^{(j)}}\right]\\
 &=\sum_{\{\mathbf z,\mathbf z'\}\in E}
 \abs{\alpha_{\mathbf z}-\alpha_{\mathbf z'}}^2,
\end{aligned}
\]
where \(E\) contains each exchange edge once. The first line compares the mean number of available exchanges with their coherence. The second shows that zero energy enforces equal amplitudes throughout the connected exchange graph.

This interpretation relies on $\sx$ flipping the occupation
defined by $\sz$.
With uncharacterized devices, shared randomness can reproduce all ideal one- and two-body Pauli $X,Z$ correlations of the Dicke state (\smref{app:data}).
The nominal $X$ measurements can produce correlated outcomes while preserving local occupations.
How can we certify exchange coherence using only two-body correlations when the measurements themselves are unknown?

\runhead{A two-body self-test}
Every exchange in \(\Hex\) involves site 1. We therefore tilt its second measurement toward the occupation axis and use the fixed excitation number to infer its occupation from the other sites.

The parties share a state \(\rho\) of arbitrary local dimensions. The inputs are independent of the source. Each party receives only its own input and returns a sign without communication. The observable for each input is the difference of the effects of a fixed binary positive operator-valued measure (POVM).

We use four strings $xy=(x,y,\ldots,y)$ with $x,y\in\{0,1\}$. Input 0 selects $Z_i$ and input 1 selects $D_1$ at site 1 or $X_j$ at $j>1$. For $a\ge0$ and $s=\sqrt{1+a^2}$ the targets are
\[
  Z_i^\id=\sz,\qquad D_1^\id=(\sx+a\sz)/s,\qquad X_j^\id=\sx .
\]
The target axes at site 1 form an angle $\theta$ with $\sin\theta=1/s$. We assume no calibration of the devices.

We retain the excitation-number condition.
On input $00$, let $P_i^b$ indicate outcome $(-1)^b$ and count $K=\sum_i P_i^1$. At \(K=k\), site 1 has \(k\) exchange partners if empty and \(n-k\) if occupied. Their number is
\[
 d=kP_1^0+(n-k)P_1^1\ge r=\min(k,n-k).
\]
Its mean gives the first sum in the exchange energy above.

To isolate the transverse signal, put $A=sD_1-aZ_1$ and $X_R=\sum_{j>1}X_j$. For the target measurements,  $A=\sx$ and $\av{AX_R}=\av d$, gives the second sum in the exchange energy. Yet even with a tilt,  shared randomness can reproduce
both $K=k$ and $\av{AX_R}=\av d$ (\smref{app:data}).
Occupation-preserving correlations can still mask a deficit in exchange coherence.

The fixed excitation number supplies a reference for testing this preserving response. Although \(D_1\) and \(Z_1\) cannot be measured together, the remaining count \(K_R=\sum_{j>1}p_j\) determines \(p_1=k-K_R\). Weighting the inferred sign \(z_1=1-2p_1\) by the number of exchange partners gives
\[
 z_1d=nK_R-kN\equiv W,\qquad N=n-1.
\] In configuration $(1,0)$, we can correlate the $D_1$
outcome with $W$ computed from the other sites.
Since $W$ is linear in their occupation count,
this requires only one- and two-body correlations.

A single flip changes the excitation number, whereas $W$
preserves it. Thus, at fixed $k$, only the
occupation-preserving component of $A$ contributes to
$\av{AW}$. Crucially, the tilt links this component to
$A^2$, which enters the normalization of the exchange
amplitudes. The correlation $\av{AW}$ therefore provides
a measurable correction to the exchange test, as shown
below (\smref{app:energy}).

We thus obtain two scores involving only unconditional
one- and two-body correlations,
\begin{equation}\label{data}
\begin{aligned}
 V&=4\mathbb E_{00}[(K-k)^2],\\
 \Delta&=2\big(\av d-\av{AX_R}-a\av{AW}\big).
\end{aligned}
\end{equation}
Products involving $A$ combine averages from separate
inputs. Both scores require only first and second moments
of the outcome at site 1 and the sum of the remaining
outcomes. We retain the definition of $W$ even when $V>0$.
Ideally $V=\Delta=0$.

\begin{theorem}[Threshold for the two scores]\label{th:exact}
For $n\ge2$ and $1\le k<n$, the conditions $V=\Delta=0$ self-test $\Dk$ and the local measurement effects if and only if
\[
 sr>N,\qquad\text{equivalently}\qquad\sin\theta<r/N .
\]
In this range, for any purification $\ps$ of $\rho$ there are local isometries $U_i$ such that
\[
 U\ps=\Dk\otimes\ket{\aux},\qquad U=\bigotimes_i U_i .
\]
The reference is untouched. For each setting $x$, outcome $(-1)^b$ and $v\in\operatorname{supp}\rho_i$,
\[
 U_i M^{(i)}_{b|x}v=(M^{(i),\id}_{b|x}\otimes I)U_i v ,
\]
where $M^{(i),\id}_{b|x}$ are the ideal qubit effects above.
\end{theorem}

At half filling $a=2$ works for all even $n$ using only pair correlations. For $W$ states Eq.~\eqref{data} requires $s>n-1$, so the two target axes approach each other as $n$ grows.

The correlation order and the number of settings per party are both minimal. With two settings per party, four input strings are also necessary (\smref{app:local}).

The threshold already appears in a local model. At $V=0$ each deterministic assignment of positive weight has $K=k$ and contributes to $\Delta/2$ the quantity
\[
 d-A(X_R+aW)=(s-a Z_1D_1)(sd-D_1X_R).
\]
The factors are at least $s-a>0$ and $sr-N$, respectively. For $sr\le N$, fix a string with $d=r$, set $D_1=Z_1$ and take independent signs $X_j$ of mean $(sr/N)Z_1$. This product strategy passes both tests. Why does the same threshold suffice for self-testing?

\runhead{Local extraction}
Copying the occupations to fresh qubits leaves a record of the string in the original system. Discarding that record would dephase the copy. For ideal qubits, flipping every occupied site returns the original register to the vacuum and erases the record.

Work on the dilated spaces, with $P_i^b=[I+(-1)^b Z_i]/2$ now projectors. The local SWAP~\cite{McKague2012,Wu2014} is
\begin{equation}\label{iso}
 U_i=\ket0\otimes P_i^0+\ket1\otimes X_iP_i^1 .
\end{equation}
At site 1 we will construct the reflection $X_1$ from $Z_1,D_1$. Since $V=4\norm{(K-kI)\psi}^2=0$,
\begin{equation}\label{out}
 U\ps=\sum_{|\mathbf z|=k}\ket{\mathbf z}\otimes\ket{\phi_{\mathbf z}},\quad
 \ket{\phi_{\mathbf z}}=\prod_i(X_i^{z_i}P_i^{z_i})\ps .
\end{equation}
To extract $\Dk$ all auxiliary vectors must coincide, including their phases. By connectivity it suffices to compare the two ends of each exchange.

Write $u_j=P_1^1P_j^0\ps$ and $v_j=P_1^0P_j^1\ps$. Up to a common isometry on the remaining sites, the coefficients of $10$ and $01$ at $1,j$ are $X_1u_j$ and $X_jv_j$. Hence
\[
 \bra{U\psi}(I-\swap_{1j})\ket{U\psi}
 =\norm{X_1u_j-X_jv_j}^2 .
\]
Distinct strings on the remaining qubits are orthogonal, so their errors cannot cancel. We seek a single \(X_1\) satisfying
\begin{equation}\label{goal}
 X_1u_j=X_jv_j\qquad(j>1).
\end{equation}
Certifying the measurements also requires \(\{Z_i,X_i\}|\psi\rangle=0\) for all \(i\) and \(A|\psi\rangle=X_1|\psi\rangle\)

\runhead{From correlations to exchange symmetry}
For ideal flips, Eq.~\eqref{goal} compares two ways to remove an excitation. The same two configurations also admit a comparison by adding one. Using the measured combination $A$ in place of $X_1$ gives the sum
\[
 \norm{Au_j-X_jv_j}^2+\norm{Av_j-X_ju_j}^2 .
\]
Each branch enters once with $A$ and once with $X_j$,
giving the average squared weight $T=(I+A^2)/2$.
Summing over all exchange partners gives the diagonal
contribution $2\av{Td}$.
Both squares have the same cross term
$-2\re\bra{u_j}AX_j\ket{v_j}$.

To turn these comparisons into an extraction, we need a reflection that reproduces their interference for every $j$. Split a local operator into the parts $O_\parallel=(O+ZOZ)/2$ and $O_\perp=O-O_\parallel$ that preserve and flip the occupation. Only the flip part at each site connects $u_j$ to $v_j$. To preserve the cross term it suffices to impose $TX_{1,\perp}=A_\perp$.

The missing part of the reflection follows from the same normalization. As a polynomial in $A$, $T$ commutes with $A$, and its anticommutator form shows that it commutes with $Z_1$. Thus $A^2$ preserves occupation, so $\{A_\perp,A_\parallel\}=0$. Since $T-I=-aZ_1A_\parallel$,
\[
 T^2=A^2+(T-I)^2=(A_\perp+sA_\parallel)^2 .
\]
As $T\ge I/2$ commutes with both parts, we can take
\begin{equation}\label{reflection}
 X_1=T^{-1}(A_\perp+sA_\parallel).
\end{equation}

Write $F_i=X_{i,\perp}$ and $B_i=X_{i,\parallel}$.
The occupation-preserving component
$
 \ket{b_i}=B_i\ps
 =\tfrac12 Z_i\{Z_i,X_i\}\ps
$
quantifies the deviation from local anticommutation. Equation~\eqref{reflection} gives $A=T(F_1+B_1/s)$. At fixed $k$ a single flip has zero expectation, leaving
\[
 \av{AX_j}=2\re\bra{u_j}TX_1X_j\ket{v_j}
                  +\tfrac1s\bra{b_1}T\ket{b_j}.
\]
The first comes from exchange, the second from preserving both occupations. Writing $\tn w^2=\bra w T\ket w$, we obtain
\begin{equation}\label{split}
 \begin{aligned}
 \E&=2\jj\tn{X_1u_j-X_jv_j}^2,\\
 \Delta&=\E-\frac2s\jj\bra{b_1}T\ket{b_j}.
 \end{aligned}
\end{equation}
Thus $\E=2\bra{U\psi}\Hex\otimes T\ket{U\psi}$ is the exchange energy of the extracted qubits weighted on the auxiliary system (\smref{app:energy}). A nonzero energy could still be hidden by the second term in $\Delta$.

\begin{figure}[!b]
\centering
\begin{tikzpicture}[x=1cm,y=1cm,font=\small,
 site/.style={circle,draw=ink,line width=.70pt,fill=white,inner sep=0pt,minimum size=6.7mm},
 flow/.style={-{Stealth[length=1.55mm,width=1.28mm]},line width=.90pt,draw=ink,shorten >=.6pt,shorten <=.5pt},
 stay/.style={flow,draw=black!57,line width=.68pt},
 lab/.style={font=\footnotesize,inner sep=0pt},
 tip/.style={site,minimum size=7.6mm,fill=ink!8}]
\definecolor{copper}{RGB}{165,60,8}
\foreach \xoff/\p/\i/\j/\v/\action in {0/a/3/4/2/Removal,4.27/b/4/3/234/Addition}{
 \begin{scope}[xshift=\xoff cm]
 \node[lab] at (0,.94) {(\p) \action};
 \node[site] (x\p) at (-1.15,0) {$23$};
 \node[site] (y\p) at (1.15,0) {$24$};
 \node[tip] (d\p) at (0,-1.34) {$\v$};
 \draw[flow] (x\p)--node[lab,below left=1.75pt,pos=.42] {$F_{\i}$} (d\p);
 \draw[flow] (y\p)--node[lab,below right=1.75pt,pos=.42] {$F_{\j}$} (d\p);
 \draw[stay] (y\p.43) .. controls +(34:.818) and +(-34:.818) .. (y\p.317);
 \node[lab,text=black!72] at (1.705,.585) {$B_{\j}$};
 \end{scope}}
\node[site,draw=black!57,fill=black!4] (c) at (0,0) {$12$};
\draw[flow,draw=black!56,line width=.78pt] (c)--node[lab,right=1.4pt,pos=.32,text=black!75] {$F_1$} (da);
\draw[stay] (xa.137) .. controls +(146:.818) and +(214:.818) .. (xa.223);
\node[lab,text=black!72] at (-1.705,.585) {$B_3$};
\draw[stay,draw=copper,line width=1.12pt] (xb.137) .. controls +(146:.818) and +(214:.818) .. (xb.223);
\node[lab,text=copper] at (2.565,.585) {$B_4$};
\end{tikzpicture}
\caption{Overlapping exchanges in $\ket{D_4^2}$. (a) The two removal paths from $23$ and $24$ are compared with the same path from $12$. (b) Applying $X_4$ to $23$ and $X_3$ to $24$ reveals the $B_4$ loop missed in (a).}
\label{fig:paths}
\end{figure}
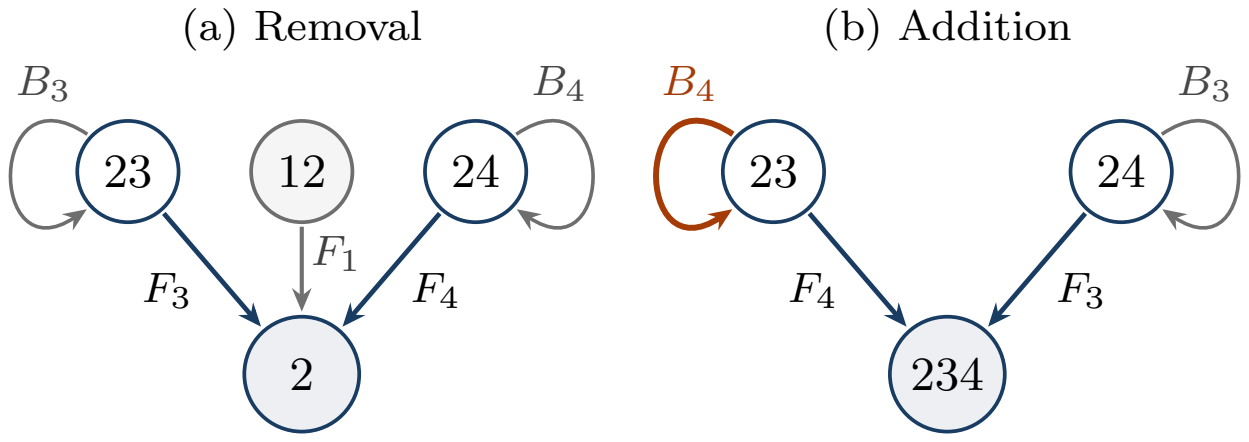

\runhead{Comparing overlapping exchanges}
A preserving response that contributes to the second term in Eq.~\eqref{split} must also contribute to the first. Quantitatively,
\begin{equation}\label{control}
 \E\ge r\left(\tn{b_1}^2+\frac1N\jj\tn{b_j}^2\right).
\end{equation}
Completing squares in Eq.~\eqref{split} then gives
\begin{equation}\label{lower}
 \Delta\ge\left(1-\frac N{rs}\right)\E
       +\frac1s\jj\tn{b_1-b_j}^2 .
\end{equation}
Both estimates are sharp. On a fixed string with $d=r$, the signs $D_1=X_j=Z_1$ give equality in both with $\E=2rs(s-a)>0$ (\smref{app:gap}).

To see why Eq.~\eqref{control} holds, we first examine
how the occupation-preserving components contribute to
the exchange error. 
Let $Q_j=(I-Z_1Z_j)/2$ select opposite occupations and $\Qb_j=I-Q_j$. Since flipping either occupation makes the two equal, the flip mismatch is captured by $\ket{e_j}=\Qb_j(F_1-F_j)\ps$. The two differences $X_1u_j-X_jv_j$ and $X_1v_j-X_ju_j$ have equal $T$ norms, since $X_1X_j$ interchanges them up to sign. The flips in the two differences end at $00$ and $11$, respectively. The preserving terms stay at $10$ or $01$. Summing both squared norms and using orthogonality gives (\smref{app:paths})
\[
 \E=\jj\big(\tn{e_j}^2+\tn{Q_j b_1}^2+\tn{Q_j b_j}^2\big).
\]
Since $\jj Q_j=d\ge rI$ on the $k$ sector, the middle terms already supply $r\tn{b_1}^2$. The last terms, however, control only $Q_jb_j$.
The complementary component $\Qb_j b_j$ can still
contribute to $\bra{b_1}T\ket{b_j}$ in Eq.~\eqref{split},
even though equal occupations preclude an exchange.

A third site allows us to control this missing component. Consider $23$ in Fig.~\ref{fig:paths}. Sites 1 and 4 are empty, so $Q_4$ misses the $B_4$ loop. But $Q_3$ selects $23$. Subtracting the two comparisons ending at $2$ cancels the common path from $12$. Now apply $X_4$ to $23$ and $X_3$ to $24$. The flips meet at $234$, and the preserving part of $X_4$ acts on the previously missed branch.

For distinct $i,j>1$ take the two branches on which exactly one of them is a partner,
\[
 x=Q_i\Qb_j\ps,\qquad y=\Qb_i Q_j\ps .
\]
Since the reflection $X_iX_j$ commutes with $T$,
\[
 \tn{X_i x-X_j y}^2=\tn{X_j x-X_i y}^2 .
\]
Direct comparisons probe \(B_ix\) and \(B_jy\) on the left but miss \(B_jx\) and \(B_iy\) on the right. On the left, cancellation of the common \(F_1\) path gives
\[
 F_i x-F_j y=\Qb_i\Qb_j(\ket{e_j}-\ket{e_i}).
\] On each side the preserving terms are mutually orthogonal and orthogonal to the flips. Dropping the squared flip difference on the right and bounding the projection on the left by the full norm gives
\[
 \tn{B_j x}^2+\tn{B_i y}^2
 \le\tn{B_i x}^2+\tn{B_j y}^2+\tn{e_j-e_i}^2 .
\]
Adding the common contributions on $Q_i Q_j$ gives
\[
 \begin{aligned}
 \tn{Q_i b_j}^2+\tn{Q_j b_i}^2
 &\le\tn{Q_i b_i}^2+\tn{Q_j b_j}^2\\
 &\quad+\tn{e_j-e_i}^2 .
 \end{aligned}
\]
For $i=j$ this is an equality. Sum over all ordered pairs and use $\tfrac12\sum_{i,j>1}\tn{e_i-e_j}^2\le N\jj\tn{e_j}^2$. Dividing by $2N$ gives
\[
 \frac1N\sum_{i,j>1}\tn{Q_i b_j}^2\le
 \jj\big(\tn{Q_j b_j}^2+\tn{e_j}^2\big).
\]
Now every $b_j$ is counted at least $r$ times before division by $N$, since $B_j$ preserves occupation. This proves Eq.~\eqref{control}. The comparison involves three sites but requires no three-body data.

\runhead{Completing the proof}.For $sr>N$, Eq.~\eqref{lower} forces $\E=0$ when both scores vanish. Equation~\eqref{goal} makes all auxiliary vectors in Eq.~\eqref{out} equal, giving $U\ps=\Dk\otimes\ket{\aux}$. Equation~\eqref{control} also gives $B_i\ps=0$ at every site. Hence $\{Z_i,X_i\}\ps=0$, or $P_i^bX_i\ps=X_iP_i^{1-b}\ps$. Substituting into Eq.~\eqref{iso} yields
\[
 UZ_i\ps=\sz^{(i)}U\ps,\qquad UX_i\ps=\sx^{(i)}U\ps.
\]
At site 1, $A_\parallel=TB_1/s$ gives $A_\parallel\ps=0$, so $T\ps=\ps$ and $A\ps=TX_1\ps=X_1\ps$. It follows that $UD_1\ps=(\sx^{(1)}+a\sz^{(1)})U\ps/s$. Each extracted qubit has full local rank, so the ideal effects preserve the local support. This transfers their action back to the original POVM effects (\smref{app:effects}), leaving the instruments unspecified.

The threshold is specific to Eq.~\eqref{data}. For $n\ge3$ at $sr=N$, Eq.~\eqref{lower} still forces the $b_i$ to coincide. For $n\ge4$ there is always a pair of equal occupations outside site 1. A common preserving response contributes there even though ideal flips cannot exchange an excitation. For $n=3$ one can instead compare the two occupations of site 1. In both cases a modified second score on the same inputs restores certification at equality and on an interval just below it (\smref{app:critical}).

\runhead{Local marginals and global certification}
For $n\ge3$, remove any party. The remaining parties admit a local model for their \emph{full} ideal statistics on the tested inputs. If site 1 is absent, they share an input and can preassign a string for each choice. Otherwise the omitted qubit provides a symmetric extension of qubit 1~\cite{Terhal2003}. Measuring $Z$ on qubit 1 and a copy of $D_1$ on the omitted qubit supplies both answers in advance. Conditional on those answers, we can preassign a string for each common input of the other parties (\smref{app:local}).

Smaller subsets inherit such models. The model can depend on the omitted party. A single local model consistent with all the pairs would reproduce both scores. For $sr>N$ the overlapping marginals therefore exclude a common local explanation~\cite{Wurflinger2012} and, by \tref{th:exact}, fix the entire state up to local isometries.

Even with all parties present, any three binary input strings admit a local model. Sample the outcomes for the coordinatewise majority input. Each minority setting occurs at most once, so conditional sampling completes the table. One-body data admit a product realization, and a party with one setting can be replaced by a classical register (\smref{app:local}).

\runhead{Optimal scaling of the fidelity loss}
At fixed $k$, $\Hex$ has unique ground state $\Dk$ and gap one for $n\ge3$. Its expectation on the extracted qubits is at most $\E$ since $2T\ge I$. Thus for $sr>N$ and $V=0$, Eq.~\eqref{lower} bounds the fidelity loss linearly in $\Delta$.

When $V>0$, $\Delta$ can have either sign. The probability outside the $k$ sector is at most $V/4$. Yet the double flip that exchanges $12$ and $23$ in Fig.~\ref{fig:exchange}(b) also couples $13$ to the vacuum. The count detects the vacuum population, whereas the transverse correlation responds to its amplitude. Projecting onto the correct sector can therefore change $\Delta$ by $O(\sqrt V)$, giving a loss of $O(\sqrt V+\abs\Delta)$ for $sr>N$ (\smref{app:gap}).

Can the full data or a better extraction improve this exponent? Let $\M$ collect all one- and two-body correlators on the four inputs. Let $\Fopt$ be the supremum of the overlap probability with $\Dk$ over local channels without communication or postselection.

For fixed $n\ge3$, $k$ and $s\ge N/r$, as $\ea\to0$,
\begin{equation}\label{rate}
 \sup_{\norm{\M-\M_{\id}}_\infty\le\ea}(1-\Fopt)
     =\Theta_{n,k,s}(\sqrt\ea).
\end{equation}
The supremum ranges over states and measurements. The scores in Eq.~\eqref{data} attain this exponent above threshold, as does the modified pair at equality. For $V=0$ the worst loss is linear in $\ea$. Constants may depend on $n$.

Add a small amplitude $t>0$ of a Dicke state at weight $k+2$ or $k-2$. This enhances every $\sx\otimes\sx$ correlation. By symmetry, mixing in a fraction $q=\Theta(t)$ of the fully dephased target cancels the first-order change for all pairs at once. Diagonal terms and single flips miss the added coherence, so all moments change by $O(t^2)$.

The fraction $q$ remains separable under local extraction. Since the largest squared Schmidt coefficient across a single-site cut is $1-r/n$, the loss is at least $qr/n$.

For a single affine score of $\M$, either dephasing preserves its ideal value or an $O(t^2)$ adjustment of $q$ restores it exactly (\smref{app:opt}). Thus one affine score cannot self-test $\Dk$ at these ideal data for $n\ge3$. Two suffice in the range of Eq.~\eqref{rate}.

Additional moments still help at finite noise. For $\ket{D_4^2}$ at $a=2$, six pair averages matching the values for $0.2\%$ white noise certify fidelity at least $0.6767$, above the biseparable bound $2/3$, without assuming a noise model (\smref{app:finite}).

\runhead{Conclusions}
We have shown that every entangled symmetric Dicke state and the associated local measurements can be self-tested using only one- and two-body correlations and two binary measurements per party. Both requirements are minimal. While the ideal Pauli \(X,Z\) correlations admit a classical simulation, tilting a single measurement at one site suffices to enable device-independent certification.

The physical origin of this result is clearest at half filling with four or more qubits. Each configuration occurs alongside its complement, from which it differs at every site. In a superposition of these two configurations alone, tracing out one particle would erase all information about their relative phase. In the Dicke state, a sequence of single-excitation exchanges connects them. Certifying coherence along these exchanges fixes their relative phase even though no two-body observable couples them directly.

For three or more parties, each proper subset admits its own local model for the full ideal statistics on the four inputs. Yet the same devices must reproduce all overlapping marginals. With a suitable tilt, their joint realization fixes the coherence of the entire superposition.

Which other many-body states uniquely determined by their few-body reduced density matrices can also be self-tested with correlations of the same order? Our results suggest that understanding how local correlations constrain global coherence may help answer this question.

\begin{acknowledgments}
This work was supported by the National Natural Science Foundation of China (Grants No.~62671305 and No.~62201252),  the Beijing Natural Science Foundation (Grant No. 4262015) and the Fundamental Research Funds for
the Central Universities (Grants No.~NS2025030 and No.~NL2026011) . We thank Remigiusz Augusiak for helpful comments on an earlier version of the manuscript. 
\end{acknowledgments}

\declaration{Author contributions}
Yunguang Han conceived the project and led the analysis and writing.
Xingyuan Bu participated in discussions, checked derivations, and contributed to revisions.
Yukun Wang examined the main proof and contributed to the structure and revision of the manuscript.

\declaration{AI use disclosure}
GPT-6 assisted with parts of the derivations and writing. The authors take responsibility for the results.

\declaration{Data availability}
Verification scripts and numerical certificates are available at \href{https://github.com/brant-fudan/dicke-state-self-testing-two-body}{github.com/\allowbreak brant-fudan/\allowbreak dicke-state-self-testing-two-body}.

\renewcommand{\bibsection}{\par\pdfbookmark[1]{References}{letter.refs}\vspace{0.6em}\noindent\rule{.25\columnwidth}{.4pt}\par}
\renewcommand{\bibpreamble}{\interlinepenalty=10000\relax}

%

\onecolumngrid
\clearpage
\twocolumngrid
\pdfbookmark[1]{Appendices and contents}{appendix.guide}
\begin{center}
\textbf{APPENDICES}
\end{center}

\noindent
Appendices~\ref{app:data}--\ref{app:paths} complete the proof of Theorem~\ref{th:exact}. The exact remainders in Appendix~\ref{app:paths} will also be needed at the threshold. Appendix~\ref{app:local} treats locality and the minimum measurement requirements.

Appendices~\ref{app:gap}--\ref{app:critical} bound the fidelity loss above and at threshold. Appendix~\ref{app:opt} proves optimality in Eq.~\eqref{rate} and rules out a single affine score. Appendix~\ref{app:finite} gives finite-noise certificates. We distinguish the fidelity $\Fout$ of Eq.~\eqref{iso} from the optimum $\Fopt$ over local channels.

\begin{center}
\textbf{CONTENTS}
\end{center}

\begingroup
\setlength{\parindent}{0pt}
\small\setlength{\parskip}{0pt}
\newcommand{\AppEntry}[3]{\par\addvspace{4.7pt}\noindent
 \hangindent=1.65em\hyperref[#2]{\makebox[1.65em][l]{\textbf{#1.}}\textbf{#3}}\nobreak\dotfill\pageref{#2}\par}
\newcommand{\SubEntry}[3]{\hangindent=3.15em\noindent\hspace*{1.65em}%
 \hyperref[#2]{\makebox[1.5em][l]{#1.}#3}\nobreak\dotfill\pageref{#2}\par}
\AppEntry{A}{app:data}{Settings and observed correlations}
\SubEntry{1}{sub:A1}{Ideal statistics}
\SubEntry{2}{sub:A2}{What a classical source can reproduce}
\SubEntry{3}{sub:A3}{Classical threshold for the two scores}
\AppEntry{B}{app:effects}{Local isometries and binary measurements}
\SubEntry{1}{sub:B1}{Common dilation and purification}
\SubEntry{2}{sub:B2}{Recovering the original effects}
\AppEntry{C}{app:energy}{Normalization and exchange energy}
\AppEntry{D}{app:paths}{Three-site comparison and exact remainders}
\AppEntry{E}{app:local}{Local models and measurement requirements}
\SubEntry{1}{sub:E1}{Locality of every proper subset}
\SubEntry{2}{sub:E2}{Measurement requirements}
\AppEntry{F}{app:gap}{Extraction fidelity and the exchange gap}
\SubEntry{1}{sub:F1}{The extracted state and its energy}
\SubEntry{2}{sub:F2}{Bounds in the correct sector}
\SubEntry{3}{sub:F3}{Interference between excitation sectors}
\AppEntry{G}{app:critical}{Self-testing at the critical tilt}
\SubEntry{1}{sub:G1}{Exchange energy and the common component}
\SubEntry{2}{sub:G2}{Mean response at the other sites}
\SubEntry{3}{sub:G3}{Exchange outside site 1 for $n\ge4$}
\SubEntry{4}{sub:G4}{Two excitation paths for $n=3$}
\SubEntry{5}{sub:G5}{Fidelity bound from the exchange comparison}
\SubEntry{6}{sub:G6}{A modified second score at the threshold}
\SubEntry{7}{sub:G7}{Extension below the original threshold}
\AppEntry{H}{app:opt}{Optimal robustness and single scores}
\SubEntry{1}{sub:H1}{Fidelity loss under errors in the full table}
\SubEntry{2}{sub:H2}{Dephasing and coherence across sectors}
\SubEntry{3}{sec:onescore}{Why one linear score cannot suffice}
\SubEntry{4}{sub:H4}{Independent tolerances on the two scores}
\SubEntry{5}{sub:H5}{Critical tilt with the mean response comparison}
\SubEntry{6}{sub:H6}{Critical tilt with the exchange comparison}
\SubEntry{7}{app:noise}{Dephasing and white noise}
\AppEntry{I}{app:finite}{Certification at finite noise}
\SubEntry{1}{sub:I1}{Data and extraction fidelity}
\SubEntry{2}{sub:I2}{Moment matrices and dual certificates}
\SubEntry{3}{sub:I3}{Permutation averages and error tolerances}
\endgroup
\appendix
\renewcommand{\theHequation}{app.\arabic{section}.\arabic{equation}}
\renewcommand{\theHsection}{app.\arabic{section}}
\renewcommand{\thefigure}{I\arabic{figure}}
\renewcommand{\theHfigure}{app.\arabic{figure}}
\setcounter{figure}{0}
\setlength{\abovedisplayskip}{8pt plus 2pt minus 3pt}
\setlength{\belowdisplayskip}{8pt plus 2pt minus 3pt}

\section{Measurement settings and observed correlations}\label{app:data}

For clarity, we give the two scores directly in terms of measured outcomes. Write $m=n-2k$, $N=n-1$, $r=\min(k,n-k)$ and $s=\sqrt{1+a^2}$ with $a\ge0$. On input $xy=(x,y,\ldots,y)$ the first party measures $Z_1$ or $D_1$, and the others measure $Z_j$ or $X_j$ with sums $Z_R$ or $X_R$. On either input with $y=0$, use $W=(mN-nZ_R)/2$ even if $V>0$. With $d=(n-mZ_1)/2$ and $A=sD_1-aZ_1$, Eq.~\eqref{data} reads
\begin{align}
 V&=\mathbb E_{00}\big[(Z_1+Z_R-m)^2\big]
   \notag\\
  &=n+m^2-2m\sum_i\av{Z_i}+2\sum_{i<j}\av{Z_iZ_j},\label{eq:vs}\\
 \Delta/2&=\av d-s\av{D_1X_R}+a\av{Z_1X_R}\notag\\
 &\quad -as\av{D_1W}+a^2\av{Z_1W}.\label{eq:ds}
\end{align}

The products $AX_R$ and $AW$ in Eq.~\eqref{data} are shorthand for linear combinations of observed correlations. In particular, there is no joint measurement of $D_1$ and $Z_1$. The square in Eq.~\eqref{eq:vs} uses outcomes, each of which squares to one even for a POVM. Expanding $W$ gives
\begin{equation}\label{eq:expanded}
 \begin{aligned}
 \Delta={}&n+m(a^2N-1)\av{Z_1}-asNm\av{D_1}\\
 &+an\sum_{j>1}\left(s\av{D_1Z_j}-a\av{Z_1Z_j}\right)\\
 &-2\sum_{j>1}\left(s\av{D_1X_j}-a\av{Z_1X_j}\right).
 \end{aligned}
\end{equation}
Only unconditional one- and two-body correlations enter (Table~\ref{tab:inputs}). At half filling $m=0$, so both scores depend on pair correlations alone.

\begin{table}[!ht]
\caption{Quantities entering the two conditions for $\Dk$, with $\mu=2k(n-k)/n$. The last column is for $\ket{D_4^2}$ at $a=2$. For $sr>N$, only $V=\Delta=0$ is required.}
\label{tab:inputs}
\setlength{\tabcolsep}{2.5pt}\small
\begin{ruledtabular}
\begin{tabular}{ccccc}
Input & Outcomes & Quantities & Ideal & $\ket{D_4^2}$\\
\hline
$00$ & $Z_1,Z_R$ & $V,\av d,\av{Z_1W}$ & $0,\mu,\mu$ & $0,2,2$\\
$01$ & $Z_1,X_R$ & $\av{Z_1 X_R}$ & $0$ & $0$\\
$10$ & $D_1,Z_R$ & $\av{D_1W}$ & $a\mu/s$ & $4/\sqrt5$\\
$11$ & $D_1,X_R$ & $\av{D_1 X_R}$ & $\mu/s$ & $2/\sqrt5$
\end{tabular}
\end{ruledtabular}
\end{table}

\subsection{Ideal statistics}\label{sub:A1}
On $\Dk$ take $Z_i=\sz^{(i)}$, $X_j=\sx^{(j)}$ for $j>1$, and $D_1=(a\sz^{(1)}+\sx^{(1)})/s$. Two sites have opposite occupations with probability $c=2k(n-k)/(nN)$. Precisely these configurations contribute to $XX$, which exchanges them with equal amplitudes. A single flip changes the excitation number. For distinct indices in each pair and $j,\ell>1$ the available moments are
\begin{equation}\label{eq:M}
 \begin{aligned}
 \av{Z_i}&=m/n, & \av{D_1}&=am/(sn),\\
 \av{X_j}&=0, & \av{Z_1X_j}&=0,\\
 \av{Z_iZ_h}&=1-2c, &\av{D_1 Z_j}&=a(1-2c)/s,\\
 \av{X_j X_\ell}&=c, &\av{D_1 X_j}&=c/s .
 \end{aligned}
\end{equation}

In particular, $\av d=Nc=2k(n-k)/n=\mu$. On input $00$, $Z_1+Z_R=m$ fixes $W=Z_1d$. The mixed terms with a single flip vanish, so $\av{AW}=0$ and $\av{AX_R}=\mu$. This verifies $V=\Delta=0$ directly.

The two scores can be evaluated using $\binom n2+3(n-1)$ distinct two-body correlators. For $\ket{D_4^2}$ this is 15, whereas Eq.~\eqref{eq:M} contains 26 entries including the means. There is no $Z_jX_\ell$ term with $j,\ell>1$ because those settings are never used together. Estimating $V$ and $\Delta$ requires only the outcome at site 1 and the sum at the other sites. Estimating the entire list requires individual outcomes.

\subsection{What a classical source can reproduce}\label{sub:A2}
For known Pauli measurements, the $Z$ data restrict the state to $K=k$. On compression to that sector, $(I-Z_iZ_j)/2-X_iX_j$ equals $I-\swap_{ij}$. Its ideal expectation vanishes for each pair. Positivity places the support in the common kernel, the one-dimensional symmetric subspace at weight $k$.

At $a=0$ a classical source reproduces even the complete table of one- and two-body Pauli $X,Z$ correlations. Draw a uniform weight-$k$ string for the $Z$ outcomes. Independently, with probability $c$ use a common fair sign at all sites for $X$, and otherwise use independent fair signs. This gives every one- and two-body $x,z$ moment of the target, including vanishing mixed moments.

For arbitrary $a$, take independent strings with the ideal distributions for $00$ and $11$. The parties return their entries from the first or second string according to their local inputs. This reproduces the full distributions on $00$ and $11$. On $01$, $\av{Z_1X_R}=\av{Z_1}\av{X_R}=0$. On $10$, $\av{D_1W}=\av{D_1}\av W=0$ because the expected number of excitations outside site 1 is $Nk/n$. Consequently
\[
 V=0,\quad \av{AX_R}=\mu,\quad \av{AW}=-a\mu,\quad \Delta=2a^2\mu.
\]
For $a>0$ these strings reproduce three of the four entries of the ideal response matrix
\[
 \begin{pmatrix}
 \av{Z_1W} & \av{Z_1X_R}\\
 \av{D_1W} & \av{D_1X_R}
 \end{pmatrix}_{\!\id}
 =\mu\begin{pmatrix}1&0\\a/s&1/s\end{pmatrix}.
\]
Only the $10$ entry distinguishes the two realizations. The model need not reproduce the full distribution on $01$.

For $\ket{D_4^2}$ it does reproduce that distribution. The symmetry $\sx^{\otimes4}$ reverses the first $Z$ outcome while preserving all other $X$ outcomes. The first sign on $01$ is therefore uniform and independent of the others. At $a=2$ we have $m=0$, $d=2$, $W=-2Z_R$ and $s=\sqrt5>3/2$. The model yields $\av{AX_R}=2$ and $\av{AW}=-4$, giving $\Delta=16$.

\subsection{Classical threshold for the two scores}\label{sub:A3}

For a local model satisfying $V=0$, refine its randomness into deterministic assignments. Every assignment of positive weight has $K=k$, since the square in $V$ is nonnegative. On such an assignment $W=Z_1d$ and
\begin{align*}
 d-A(X_R+aW)&=(s-a Z_1D_1)(sd-D_1X_R).
\end{align*}
The first factor is at least $s-a>0$, and the second is at least $sr-N$. For $sr\ge N$ this gives the sharp classical bound $\Delta\ge2(s-a)(sr-N)$ at $V=0$. To see tightness, fix a weight-$k$ string with $d=r$ and set $D_1=Z_1$. Let the other sites return independent $X_j$ with mean $tZ_1$, $-1\le t\le1$. Then
\[
 V=0,\qquad \Delta=2(s-a)(sr-Nt).
\]
Taking $t=1$ attains the bound. For $sr\le N$, $t=sr/N$ makes both scores vanish on a product realization.

\section{Local isometries and binary measurements}\label{app:effects}

\subsection{Common dilation and purification}\label{sub:B1}

Let $\ps$ be a purification of $\rho$ on the original local spaces and a reference system. For a binary POVM with effects $M_0,M_1$, the observable $O=M_0-M_1$ is a Hermitian contraction. Both settings at site $i$ admit the common embedding $J_i v=(v,0)$ into two copies of the local space, with reflections
\[
 \widehat O=\begin{pmatrix}
 O&(I-O^2)^{1/2}\\ (I-O^2)^{1/2}&-O
 \end{pmatrix}.
\]
The blocks commute, so $\widehat O^2=I$. Its effects $\widehat M_b=[I+(-1)^b\widehat O]/2$ satisfy $J_i^\dagger\widehat M_bJ_i=M_b$. Write $J=\bigotimes_i J_i$ and $\ket{\widehat\psi}=J\ps$, with the identity on the reference system understood. This embedding preserves all joint probabilities. Let $\widehat U_i$ denote the SWAP of Eq.~\eqref{iso} on the extended space. Its restriction $U_i=\widehat U_iJ_i$ is the local isometry in Theorem~\ref{th:exact}. With $\widehat U=\bigotimes_i\widehat U_i$ we have $U=\widehat UJ$. The main text identifies $\ps$ with $J\ps$ and suppresses the hats on the extended spaces.

\subsection{Recovering the original effects}\label{sub:B2}

The dilation preserves probabilities by construction. To recover the action of the original effects on vectors, we also need to show that the dilated effects preserve the local supports.

Let $S_i$ be the local support of $\ket{\widehat\psi}$. By the Schmidt decomposition, $X_{i,\parallel}\ket{\widehat\psi}=0$ implies that $X_{i,\parallel}$ vanishes on every local Schmidt vector with nonzero coefficient and hence on their closed span $S_i$. For $v\in S_i$ this gives $P_i^b X_iv=X_iP_i^{1-b}v$, so
\begin{align*}
 \widehat U_iX_iv&=\ket0\otimes X_iP_i^1v+\ket1\otimes P_i^0v\\
        &=(\sigma_x\otimes I)\widehat U_iv .
\end{align*}
Also $\widehat U_i Z_i=(\sigma_z\otimes I)\widehat U_i$. At site 1 we have $A_\parallel v=TX_{1,\parallel}v/s=0$, so $Tv=v$ and $Av=TX_{1,\perp}v=X_{1,\perp}Tv=X_1v$. Thus $\widehat U_1D_1v=(D_1^\id\otimes I)\widehat U_1v$.

Compression of a dilated effect reproduces its probabilities, but the action on a vector could in principle have a component outside the embedded space. The full local rank of the target qubit excludes this possibility. Indeed, the reduced state of $\widehat U\ket{\widehat\psi}=\Dk\otimes\ket{\aux}$ at site $i$ is
\[
 \left(\frac{n-k}{n}\ket0\bra0+\frac{k}{n}\ket1\bra1\right)
 \otimes\rho_i^{\rm aux}.
\]
Both qubit weights are positive. Therefore $\widehat U_iS_i=\mathbb C^2\otimes\operatorname{supp}\rho_i^{\rm aux}$ is invariant under every ideal effect $M_b^\id\otimes I$. Since $\widehat U_i\widehat M_b=(M_b^\id\otimes I)\widehat U_i$ on $S_i$ and $\widehat U_i$ is injective, $\widehat M_b S_i\subseteq S_i$. For $v$ in the support of the original reduced state, $J_iv\in S_i$. As $S_i$ is contained in the range of $J_i$, we obtain
\[
 J_iM_bv=J_iJ_i^\dagger\widehat M_b J_i v=\widehat M_b J_i v .
\]
Thus for either setting $x$ at site $i$ and $v\in\operatorname{supp}\rho_i$,
\begin{equation}
  U_i M_{b|x}^{(i)}v=(M_{b|x}^{(i),\id}\otimes I)U_i v .
\end{equation}
Here the ideal effect is $[I+(-1)^b O^\id]/2$ for the corresponding ideal observable. Tracing out the reference system gives
\[
 U\rho U^\dagger=\Dn\otimes\rho_{\rm aux}.
\]
The instrument implementing each POVM remains unspecified.

\section{Normalization and exchange energy}\label{app:energy}

\emph{Why the relative weight is fixed.} Keep $A=sD_1-aZ_1$ and vary only the coefficient of $\av{AW}$ in Eq.~\eqref{data}. Write $\Delta_\lambda/2=\av d-\av{AX_R}-\lambda\av{AW}$. With the remaining settings ideal, rotate $D_1$ from $\theta$ to $\theta+\delta$ in the $xz$ plane. Then $A=f\sx+z\sz$, with
\[
 f=\cos\delta+a\sin\delta,\qquad z=a(\cos\delta-1)-\sin\delta .
\]
On $\Dk$ the second row of the response matrix in \sref{sub:A2} is $\mu(\cos(\theta+\delta),\sin(\theta+\delta))$. More generally it reads out the $z$ and $x$ coefficients of a qubit observable in units of $\mu$, since $\av W=\av{X_R}=0$ and the state and the other observables are real.

Mix a fraction $q$ of the fully dephased Dicke state into the target, using the same rotated measurement on both components. Dephasing removes the exchange signal and leaves the occupations intact. The two responses are $\av{AX_R}=\mu(1-q)f$ and $\av{AW}=\mu z$. Thus
\[
 V=0,\qquad \Delta_\lambda/(2\mu)=1-(1-q)f-\lambda z .
\]
If $\lambda\ne a$, then $f+\lambda z-1=(a-\lambda)\delta+O(\delta^2)$ is positive for one sign of a sufficiently small rotation. Taking $q=(f+\lambda z-1)/f\in(0,1)$ restores both ideal scores. The separable fraction prevents perfect extraction by Eq.~\eqref{sep}. Hence the relative weight in this family is necessary even for exact self-testing.

For $\lambda=a$ and $q=0$, the constraint $f^2+(a+z)^2=s^2$ gives $2(1-f-az)=(1-f)^2+z^2$. It also yields
\[
 \tfrac12(1+f^2+z^2)=1-az,\qquad f^2+s^2z^2=(1-az)^2 .
\]
The corrected count carries exactly the length of $(f,sz)$. We now derive the corresponding normalization without any assumption on the devices.

\emph{A common reflection.} For arbitrary dilated observables, expanding $(A+aZ_1)^2=s^2I$ gives
\[
 A^2=I-2aZ_1A_\parallel,\qquad T=I-aZ_1A_\parallel .
\]
Thus $T$ commutes with $Z_1$ and, being a polynomial in $A$, with $A$. It therefore commutes with both settings and both parts of $A$. Since $W\ps=Z_1d\ps$ for $K\ps=k\ps$ and $A_\perp$ changes $K$, one has
\[
 \av{AW}=\av{A_\parallel Z_1d},\qquad
 \av{d-aAW}=\av{Td}.
\]
In particular, the proof uses $W\ps=Z_1d\ps$ only on the input state. Neither $A^2$ nor an anticommutator needs to be measured.

To separate the sector constraint from the normalization, first take an arbitrary input $\ps$. Fix $j>1$ and abbreviate $u=u_j$, $v=v_j$. As $u+v=Q_j\ps$ and $T$ preserves every occupation, the removal and addition errors sum to
\begin{multline*}
 \norm{Au-X_jv}^2+\norm{Av-X_ju}^2\\
 =2\av{TQ_j}-4\re\bra u AX_j\ket v .
\end{multline*}
The two cross terms have equal real parts since $AX_j$ is Hermitian. For $K\ps=k\ps$ we also have $\sum_{j>1}Q_j\ps=d\ps$. A double flip at $1,j$ stays in the sector only on $u$ and $v$. Thus, to obtain $\Delta$ from the sum of these distances over $j$, it remains to subtract $2\sum_{j>1}\av{A_\parallel X_{j,\parallel}}$.

Since $A^2$ preserves occupation, its flip part $\{A_\perp,A_\parallel\}$ is zero. Consequently
\[
 T^2=A^2+(T-I)^2=A_\perp^2+s^2A_\parallel^2
     =(A_\perp+sA_\parallel)^2.
\]
Since $T\ge I/2$ commutes with both parts of $A$, $X_1=T^{-1}(A_\perp+sA_\parallel)$ is a reflection. Every $X_i$ preserves the $T$ norm. In the cross term only the flip part at each site connects $u$ and $v$. Hence
\[
 \bra u AX_j\ket v=\bra u TX_1X_j\ket v ,
\]
and the two squared distances above sum to $2\tn{X_1u-X_jv}^2$ for any input. This proves Eq.~\eqref{split} on the $k$ sector since $A_\parallel=TX_{1,\parallel}/s$.

\emph{Exchange on the extracted qubits.} Since $I-\swap=(\ket{10}-\ket{01})(\bra{10}-\bra{01})$, each exchange term is twice the singlet projector. Summing over partners and weighting the auxiliary systems by $T$ gives
\begin{equation}
 \E=2\bra{U\psi}\Hex\otimes T\ket{U\psi}.
 \label{ham}
\end{equation}
Here $\Hex=\sum_{j>1}(I-\swap_{1j})$. Indeed,
\[
 \begin{aligned}
 \bra{10}_{1j}U\ps&=U_{\rm rest}X_1u_j,\\
 \bra{01}_{1j}U\ps&=U_{\rm rest}X_jv_j,
 \end{aligned}
\]
where $U_{\rm rest}$ acts outside $1,j$ and preserves both the ordinary and the $T$-weighted distances. In Eq.~\eqref{out},
\[
 \tn{X_1u_j-X_jv_j}^2
 =\sum_{\mathbf w}\tn{\phi_{10,\mathbf w}-\phi_{01,\mathbf w}}^2,
\]
where $\mathbf w$ labels the remaining bits. Errors on distinct strings cannot cancel. This also explains why invariance of a density matrix under permutations would be too weak. A fully dephased Dicke state has this invariance but has exchange energy $2k(n-k)/n$, since each opposite pair contributes one.

\section{Three-site comparison and exact remainders}\label{app:paths}

The following decompositions hold for any input. We use $u=u_j$ and $v=v_j$ for the two opposite occupations. Since $X_1X_j$ preserves the $T$ norm, the contribution of $j$ to $\E$ is the sum of the squared $T$ norms of the two rows
\begin{align*}
 X_1u-X_jv&=\underbrace{X_{1,\perp}u-X_{j,\perp}v}_{00}
 +\underbrace{X_{1,\parallel}u}_{10}-\underbrace{X_{j,\parallel}v}_{01},\\
 X_1v-X_ju&=\underbrace{X_{1,\perp}v-X_{j,\perp}u}_{11}
 +\underbrace{X_{1,\parallel}v}_{01}-\underbrace{X_{j,\parallel}u}_{10}.
\end{align*}
The labels give occupations at $1,j$. Terms within a row are $T$-orthogonal, as are the two terms in each column. Write $\ket{f_i}=F_i\ps$. Since either flip exchanges $Q_j$ and $\Qb_j$, the first column sums to $(F_1-F_j)Q_j\ps=\Qb_j(\ket{f_1}-\ket{f_j})=\ket{e_j}$. The other columns sum to $Q_j\ket{b_1}$ and $-Q_j\ket{b_j}$. This proves the decomposition of $\E$ used in the text.

The term $Q_j b_j$ misses the part of $b_j$ on which $j$ has the same occupation as site 1. To compare it with $Q_i b_j$, restrict attention to strings on which exactly one of $i,j$ is a partner. For distinct $i,j>1$ write $x=Q_i\Qb_j\ps$ and $y=\Qb_iQ_j\ps$. The two endpoint amplitudes in Fig.~\ref{fig:paths} generalize to
\begin{align*}
 \Qb_i\Qb_j(\ket{f_i}-\ket{f_j})&=F_i x-F_j y,\\
 Q_iQ_j(\ket{f_i}-\ket{f_j})&=F_i y-F_j x .
\end{align*}
Both squared norms contain $-2\re\bra x TF_iF_j\ket y$. Their difference is the $T$-weighted expectation of
\[
 \begin{aligned}
 (F_i-F_j)P(F_i-F_j)
 &=(Q_i-Q_j)(F_i+F_j)(F_i-F_j)\\
 &=(Q_i-Q_j)(B_j^2-B_i^2),
 \end{aligned}
\]
since $F_i$ exchanges $Q_i$ and $\Qb_i$ and commutes with $Q_j$, and similarly for $F_j$. Here $P=I-Q_i-Q_j$. In the second equality we used $[F_i,F_j]=0$ and $F_i^2=I-B_i^2$, the occupation-preserving part of $X_i^2=I$. The last expression compares the two assignments of $Q_i,Q_j$ to $b_i,b_j$.

Equivalently, $X_iX_j$ maps $X_i x-X_j y$ to $X_j x-X_i y$ and commutes with $T$. Resolving each vector into its three orthogonal occupation sectors gives the same difference of squares. This is the reflection argument used in the main text.

At the first endpoint $\Qb_i\Qb_j(\ket{f_i}-\ket{f_j})=\Qb_i\Qb_j(\ket{e_j}-\ket{e_i})$, since $\ket{f_1}$ cancels. The components of $\ket{e_j}-\ket{e_i}$ outside this endpoint are $Q_i\ket{e_j}$ and $-Q_j\ket{e_i}$. They are orthogonal since $Q_i\ket{e_i}=Q_j\ket{e_j}=0$. Including the second endpoint gives the full remainder
\begin{equation}
 \begin{aligned}
 R_{ij}=\tn{Q_i e_j}^2+\tn{Q_j e_i}^2+\tn{Q_iQ_j(f_i-f_j)}^2 .
 \end{aligned}
\end{equation}
Restoring these three squares gives
\begin{multline*}
 \tn{Q_i b_j}^2+\tn{Q_j b_i}^2+R_{ij}\\
 =\tn{Q_i b_i}^2+\tn{Q_j b_j}^2+\tn{e_i-e_j}^2 .
\end{multline*}
With $R_{ii}=0$ this also holds for $i=j$. Summing over all ordered pairs counts each off-diagonal comparison twice. The error terms satisfy
\[
 \tfrac12\sum_{i,j>1}\tn{e_i-e_j}^2
 =N\sum_{i>1}\tn{e_i}^2-\Big\|\sum_{i>1} e_i\Big\|_T^2 .
\]
Combining this identity with the decomposition of $\E$ gives
\begin{equation}
 \begin{aligned}
 \E&=\jj\tn{Q_j b_1}^2+\frac1N\sum_{i,j>1}\tn{Q_i b_j}^2\\
 &\quad +\frac1N\Big\|\sum_{i>1} e_i\Big\|_T^2
 +\frac1N\sum_{1<i<j} R_{ij}.
 \end{aligned}\label{exactsum}
\end{equation}
For $n=2$ the last sum is empty. With $K=k$, each $b_i$ stays in the same sector because $B_i$ preserves occupation. Thus for every $i$, including $i=1$,
\[
 \jj\tn{Q_j b_i}^2=\bra{b_i}Td\ket{b_i}\ge r\tn{b_i}^2 .
\]
This proves Eq.~\eqref{control}. Before the final bound by $r$, every string is counted with its actual number $d$ of partners. Equation~\eqref{exactsum} holds with any positive weight commuting with all $Z_i,X_i$. At the threshold we will use this freedom and both remainders (\smref{app:critical}).

\section{Local models and measurement requirements}\label{app:local}

\subsection{Locality of every proper subset}\label{sub:E1}

It suffices to construct a model after omitting one party. Any further marginal inherits that model. When party 1 is omitted the others share an input $y$. Sample one complete outcome string for each $y$ in advance and distribute the two entries for each site to that party.

Now omit $j>1$. In the ideal state measure $Z$ at site 1 and a copy of $D_1$ at $j$, with outcomes $a_0,a_1$. This auxiliary measurement at $j$ is used only to construct the model. By permutation symmetry, qubit $j$ is a symmetric extension of qubit 1 relative to the remaining qubits. Let $Q_y(a_0,a_1,\mathbf b)$ be the joint distribution when the sites other than 1 and $j$ use input $y$ and give the string $\mathbf b$. By no-signaling, the marginal $q(a_0,a_1)$ is independent of $y$.

Draw a shared table $(a_0,a_1,\mathbf b_0,\mathbf b_1)$ before the inputs are chosen, with probability
\[
 q(a_0,a_1)\prod_{y=0}^1 Q_y(\mathbf b_y\mid a_0,a_1).
\]
Conditional distributions on null events can be chosen arbitrarily. Party 1 returns $a_x$ and each other retained party returns its own entry of $\mathbf b_y$. For $x=0$, summing over $a_1$ gives the required marginal. For $x=1$, sum over $a_0$ and interchange sites 1 and $j$. This gives the other marginal by exchange symmetry.

The table may depend on which party is omitted. The construction reproduces the full distributions for the restrictions of our four strings. It makes no claim for mixed choices of inputs among sites $2,\ldots,n$.

\subsection{Measurement requirements}\label{sub:E2}

Across any nontrivial bipartition of $\Dk$, at least two different excitation numbers occur on one side. Each is paired with a distinct number on the other side. The corresponding sectors are orthogonal on both sides, so the Schmidt rank is at least two. The product of the reduced states reproduces all one-body statistics. If any party $i$ has just one setting with effects $M_b$, its outcomes can instead be stored in a classical register. The state
\begin{equation}
 \sum_b\ket b\bra b\otimes\operatorname{Tr}_i
 \big[(\sqrt{M_b}\otimes I)\rho(\sqrt{M_b}\otimes I)\big]
\end{equation}
reproduces all the data by reading $b$. It is separable across that cut, precluding local extraction of $\Dk$.

It remains to show why four strings are necessary when each party has two settings. Consider any three input strings $x^{(t)}$ and their coordinatewise majority $y$. A quantum realization defines a joint distribution for $y$ even if it was never queried. Sample it and store the answers for the majority settings. For each $t$, put $I_t=\{i:x_i^{(t)}=y_i\}$ and let $J_t$ be the complement. No-signaling gives the correct marginal on $I_t$ for input $x^{(t)}$. 

Fill the minority settings on $J_t$ jointly from $p(a_{J_t}\mid a_{I_t},x^{(t)})$. Conditional laws on null events may be chosen arbitrarily. The $J_t$ are disjoint because a site disagrees with its majority at most once. No answer is overwritten. Assign unused settings arbitrarily. The resulting table simulates all three distributions with shared randomness. Fewer strings are covered by repetition.

The restriction to one affine score is treated in Appendix~\ref{app:opt}.

\section{Extraction fidelity and the exchange gap}\label{app:gap}
\subsection{The extracted state and its energy}\label{sub:F1}

We use the overlap probability with the target as our fidelity convention. For a realization with source $\rho$, define
\begin{equation}
 \Fopt=\sup_{\Lambda_1,\ldots,\Lambda_n}
 \bra{D_n^k}(\Lambda_1\otimes\cdots\otimes\Lambda_n)(\rho)\Dk ,
 \label{fopt}
\end{equation}
where each $\Lambda_i$ is a trace-preserving local quantum channel to a qubit~\cite{Kaniewski2016}. There is no communication or postselection. We optimize separately for each realization. Applying the embeddings and Eq.~\eqref{iso}, then discarding the auxiliary systems, gives an admissible extraction with fidelity $\Fout\le\Fopt$.

Let $P_{K=k}$ project onto $K=k$ after dilation, and let $Q_k^{\out}$ project onto the corresponding output sector. Write
\[
 \phi=P_{K=k}\psi,\qquad \xi=\psi-\phi,\qquad
 p_{\rm out}=\norm\xi^2\le V/4 .
\]
We keep both components unnormalized and use $\av O_v=\bra v O\ket v$. The inequality follows from the unit spacing of the spectrum of $K$. Since $Q_k^{\out}U=UP_{K=k}$, the wrong sector contributes exactly $p_{\rm out}$ to the loss.

Within the correct sector we distinguish the ordinary exchange energy $E(\phi)=\bra{U\phi}\Hex\otimes I\ket{U\phi}$ from the weighted quantity $\E(\phi)$ in Eq.~\eqref{ham}. The former detects any departure from the symmetric subspace. To compute its gap, set $\mathbf S_i=\boldsymbol\sigma^{(i)}/2$ and $\mathbf J_R=\sum_{j>1}\mathbf S_j$. Then
\[
 \Hex=\tfrac N2 I+\mathbf J_R^2+\tfrac34 I
                 -(\mathbf J_R+\mathbf S_1)^2 .
\]
Coupling spin $\ell$ of the other qubits to spin $1/2$ gives eigenvalues $N/2-\ell$ and $N/2+\ell+1$ for total spin $\ell+1/2$ and $\ell-1/2$, respectively, whenever allowed. All positive eigenvalues are at least one. The kernel is the spin-$n/2$ symmetric subspace. At weight $k$ it has a single direction, $\Dk$, with spin projection $n/2-k$. Consequently
\begin{equation}\label{gap}
 1-\Fout=p_{\rm out}+\av{Q_k^{\out}-\Dn}_{U\phi}
 \le p_{\rm out}+E(\phi).
\end{equation}
For $n\ge3$, the multiplet with $\ell=N/2-1$ and total spin $n/2-1$ occurs at every weight $1\le k<n$ and gives gap one. For $n=2$ the gap is two.

\subsection{Bounds in the correct sector}\label{sub:F2}

We now relate this energy to the measured score. Set $\whD=2[d-A(X_R+aW)]$, $\Delta_k=\av{\whD}_\phi$, and use $b_i=X_{i,\parallel}\phi$ in this and the following appendices. On the $k$ sector Eqs.~\eqref{split} and~\eqref{control} hold for any $\phi$. In particular, with $\SC=N/r$,
\begin{align}
 \Delta_k&\ge (1-\SC/s)\E(\phi)
          +\frac1s\jj\tn{b_1-b_j}^2,\label{remainder}\\
 \Delta_k&\le (1+\SC/s)\E(\phi)
          -\frac1s\jj\tn{b_1+b_j}^2 .\nonumber
\end{align}
These follow by expanding the squares. The coefficients of $\E$ are sharp even if the squares are omitted. On a fixed string with $d=r$, use the scalar signs $D_1=Z_1$ and $X_j=\pm Z_1$ with the same choice at every $j$. Then $\E=2rs(s-a)$ and $\Delta=2(s-a)(sr\mp N)$.

By the anticommutator bound for two reflections,
\begin{equation}\label{tau}
 T=s^2 I-\tfrac12as\{Z_1,D_1\}\ge\tau I,\qquad
 \tau=s(s-a)=\frac1{1+a/s}.
\end{equation}
Hence Eq.~\eqref{ham} gives $\E(\phi)\ge2\tau E(\phi)$. Define $\kappa=(1-\SC/s)\tau$. In the strict range $s>\SC$ we obtain $2\kappa E(\phi)\le\Delta_k$. For $V=0$ this gives $1-\Fout\le\Delta/(2\kappa)$.

\subsection{Interference between excitation sectors}\label{sub:F3}

For $V>0$ the observed $\Delta$ may have either sign. Write $h=n-r$ and $w_*=\min(Nh,n+h)$. For every $s>\SC$ we obtain
\begin{equation}\label{bound}
\begin{aligned}
 2\kappa(1-\Fout)&\le\Delta+2[N(s+a)+ash]\sqrt V\\
 &\quad+\tfrac12a(s+a)w_*V .
\end{aligned}
\end{equation}
To prove it, put $\delta O=\av O_\psi-\av O_\phi$. The decomposition
$\delta O=\bra\xi O\ket\psi+\bra\phi O\ket\xi$ gives
\begin{equation}\label{off}
 \abs{\delta O}\le\norm O\sqrt V .
\end{equation}
Combining Eq.~\eqref{gap} with the projected bound gives
\begin{align*}
 2\kappa(1-\Fout)&\le\Delta-2\av{d-\kappa I}_\xi+2\delta(AX_R)+2a\,\delta(AW).
\end{align*}
The second term is nonpositive since $d\ge rI$ and $\kappa<1$. Apply Eq.~\eqref{off} to $AX_R$, using $\norm{AX_R}\le N(s+a)$.

For $AW$ separate the interference and the diagonal contribution. Only $A_\perp$ connects $\phi$ to $\xi$, and $\norm{A_\perp}\le s$, $\norm{W\phi}\le h$. Thus $2\abs{\bra\xi AW\ket\phi}\le sh\sqrt V$. On the whole space,
\[
 W=Z_1d+n(K-kI),\qquad \abs W\le Nh I.
\]
On the complement of $P_{K=k}$, both $I$ and $\abs{K-kI}$ are bounded by $(K-kI)^2$. Hence $\abs W\le w_*(K-kI)^2$ there. Since $A$ commutes with $W$, $\abs{\av{AW}_\xi}\le(s+a)w_*V/4$. This proves Eq.~\eqref{bound}. The estimate is independent of the local dimensions.

\section{Self-testing at the critical tilt}\label{app:critical}

At $s=\SC=N/r$ the coefficient of $\E$ in Eq.~\eqref{lower} vanishes. The two zero scores still force the occupation-preserving components $b_i$ to coincide. The classical assignment saturating the bound shows that this common vector can be nonzero. Its norm is the missing information.

We consider $n\ge3$, so $a>0$. The same four inputs allow two further checks. The first compares site 1 with the mean response of all other sites. The second uses the fact that ideal flips contribute nothing on pairs of equally occupied sites. For $n\ge4$ such a pair always exists among the sites other than site 1. We use
\begin{align}
 \widehat C&=sA(mI-Z_R)-Z_1X_R/N,\label{C}\\
 \widehat C_{\rm ex}&=\sum_{1<i<j}(X_iX_j-Q_{ij}),\quad n\ge4,\label{Y}\\
 Q_{ij}&=(I-Z_iZ_j)/2,\qquad \overline Q_{ij}=I-Q_{ij} .\nonumber
\end{align}
Here $C,\Cex$ denote expectations. A subscript $k$ on any score denotes its quadratic form on the unnormalized $\phi=P_{K=k}\psi$. In the ideal realization $C=0$ because $A=\sx$ and every term changes the excitation number. For $n\ge4$, the second comparison measures the excess transverse correlation over the expected number of opposite pairs,
\begin{equation}\label{score}
 \Cex=\sum_{1<i<j}\left(\av{X_iX_j}-\frac{1-\av{Z_iZ_j}}{2}\right).
\end{equation}
It vanishes ideally because the two terms in each summand coincide. The three-qubit case requires a different comparison, given in Eq.~\eqref{three}.

For $Y=C$ or $\Cex$ let $\mathcal L_Y(v,\delta,w)$ be the supremum of $1-\Fopt$ over realizations with $V\le v$, $\abs\Delta\le\delta$, and $\abs Y\le w$. Both triples self-test the state and effects at zero error. Their worst-case fidelity losses obey different power laws,
\begin{align}
 \mathcal L_C(v,\delta,w)&=\Theta(v^{1/4}+\sqrt\delta+w),\label{slow}\\
 \mathcal L_{C_{\rm ex}}(v,\delta,w)&=\Theta(\sqrt v+\delta+w).
 \label{fast}
\end{align}
These statements hold for all sufficiently small nonnegative tolerances, including when any two vanish. The constants may depend on $n,k$. The difference in powers arises because even a small mismatch between the $b_i$ enters $C$ to first order. In the exchange comparison its effect on the bound can be made quadratic. We derive this distinction below and prove the matching lower bounds in Appendix~\ref{app:opt}.

For Eq.~\eqref{rate} only the exchange comparison is needed. After Sec.~\ref{sub:G1}, one can proceed to Sec.~\ref{sub:G3} for $n\ge4$ or Sec.~\ref{sub:G4} for $n=3$. Sections~\ref{sub:G5} and~\ref{sub:G6} then use the sign of the exchange correction to absorb it into a modified second score $S$, keeping $V$ as the first score.

\subsection{Exchange energy and the common component}\label{sub:G1}

We first isolate the part of the energy left uncontrolled by $\Delta_k$. All sums over sites in this appendix run from 2 to $n$ unless stated otherwise. On the unnormalized projection $\phi$ of Appendix~\ref{app:gap}, set
\[
 G=2E(\phi)-\frac{2}{s}\sum_j\re\langle b_1|b_j\rangle .
\]
This is $\Delta_k$ with ordinary inner products in place of the $T$-weighted ones. Evaluate $b_i,e_j,f_i$ and the remainder $R_{ij}$ of Appendix~\ref{app:paths} on $\phi$. Denote the remainder with ordinary norms by $R_{ij}^{(0)}$. With $z=\sum_j\norm{b_j-b_1}^2$, Eq.~\eqref{exactsum} gives
\begin{equation}\label{G}
\begin{aligned}
 G&=\av{d-rI}_{b_1}+\frac1N\sum_j\av{d-rI}_{b_j}+\frac zs\\
 &\quad+\frac1N\Big\|\sum_j e_j\Big\|^2
      +\frac1N\sum_{i<j}R_{ij}^{(0)} .
\end{aligned}
\end{equation}
Indeed, replace $T$ by $I$ in the path comparison, use $\sum_j Q_j=d$ on every $b_i$, and complete the squares. Weighting the same expression by $T$ gives $\Delta_k$ by Eq.~\eqref{split}. As $T$ commutes with every occupation projector, replacing it by $T-\tau I$ leaves each term nonnegative. Thus $\Delta_k\ge\tau G$. In particular, putting $B=\norm{b_1}$,
\begin{equation}\label{bridge}
 z\le sG,\qquad 2E(\phi)\le2G+3rB^2 .
\end{equation}
For the second inequality insert $b_j=b_1+(b_j-b_1)$ into $G$ and bound the cross term by $2B\sqrt{rG}\le rB^2+G$.

It remains to bound $B^2$. We will use the fact that each occupation-preserving part is a local sign times a contraction commuting with both settings. Indeed,
\[
 L_i=\tfrac12\{Z_i,X_i\},\qquad
 B_i=Z_iL_i,\qquad F_i^2=I-L_i^2 .
\]
Each $L_i$ is a Hermitian contraction commuting with $Z_i$ and $X_i$ by the reflection identities. At site 1 we also need commutation with the measured $D_1$. Since $T=I-aZ_1A_\parallel$ and $sA_\parallel=TX_{1,\parallel}$,
\begin{equation}\label{TL}
 T-I=-\eta T L_1,\qquad \eta=a/s .
\end{equation}

Hence $L_1=(T^{-1}-I)/\eta$ commutes with $D_1$. All $L_i$ therefore commute with every measured setting and every $F_j$.

\subsection{Comparison with the mean response at the other sites}\label{sub:G2}

The factor $mI-Z_R$ in Eq.~\eqref{C} supplies the sign of site 1 on $\phi$. Single flips have zero expectation on this sector. With $\bar b=\sum_j b_j/N$, the two terms of $C_k$ therefore compare $Tb_1$ and $\bar b$ against the same vector $Z_1\phi$. Substitution of Eq.~\eqref{TL} gives
\begin{equation}\label{Cidentity}
 C_k=\re\langle Z_1\phi|b_1-\bar b\rangle
                         -\eta\tn{b_1}^2 .
\end{equation}
The first term has magnitude at most $\sqrt{z/N}$. Therefore
\[
 \eta\tau B^2\le\abs{C_k}+\sqrt{G/r}.
\]
At zero error this forces $B=0$. For noisy inputs Eq.~\eqref{off} gives $G\le(\delta+\norm{\whD}\sqrt v)/\tau$ and $\abs{C_k}\le w+\norm{\widehat C}\sqrt v$. Interference between excitation sectors already costs a square root in $v$. The linear dependence on $b_1-\bar b$ in Eq.~\eqref{Cidentity} costs a second square root when we bound $B^2$. Equations~\eqref{gap} and~\eqref{bridge} now give the upper bound in Eq.~\eqref{slow}.

\subsection{Exchange on pairs outside site 1 for four or more qubits}\label{sub:G3}

Among three or more sites, at least two have equal occupations on every string. Such a pair cannot exchange an excitation, but a common occupation-preserving component contributes to its transverse correlation. To isolate that contribution in the presence of exchange errors, put $h_{ij}=\overline Q_{ij}(f_i-f_j)$ for distinct $i,j>1$. We claim
\begin{equation}\label{pairid}
\begin{aligned}
2\av{X_iX_j-Q_{ij}}_\phi
&=\norm{\overline Q_{ij} b_i}^2+\norm{\overline Q_{ij} b_j}^2\\
 &\quad-\norm{b_i-b_j}^2-\norm{h_{ij}}^2 .
\end{aligned}
\end{equation}
To check it, use $h_{ij}=(F_i-F_j)Q_{ij}\phi$. Expanding its norm gives
\begin{align*}
 \norm{h_{ij}}^2&=2\av{Q_{ij}}_\phi-2\av{F_iF_j}_\phi
                  -\norm{Q_{ij}b_i}^2-\norm{Q_{ij}b_j}^2 ,
\end{align*}
since only opposite occupations contribute to a double flip. Add the unchanged part $2\re\langle b_i|b_j\rangle$ of the transverse correlation to obtain Eq.~\eqref{pairid}.

We must control possible cancellations by the two negative terms. Set $w_j=b_j-b_1$. Substituting in the decomposition of $\E$ into three squares, now with unit weight, gives
\begin{align}
 \sum_j\norm{e_j}^2
 &=G-2\av{d-rI}_{b_1}-\sum_j\norm{Q_jw_j}^2\nonumber\\
 &\quad+2\sum_j\re\langle (I/s-Q_j)b_1|w_j\rangle\nonumber\\
 &\le G+2\sqrt N B\sqrt z .\label{econtrol}
\end{align}
The last line follows from $\norm{I/s-Q_j}\le1$. The two endpoints of the three-site comparison partition the subspace where sites $i,j$ agree,
\[
 \overline Q_{ij}=\Qb_i\Qb_j+Q_iQ_j .
\]
On the first, the difference of flips is the projection of $e_j-e_i$. On the second, its squared norm is included in $R_{ij}^{(0)}$. Hence
\begin{align*}
 \sum_{i<j}\norm{h_{ij}}^2
 &\le N\sum_j\norm{e_j}^2+\sum_{i<j}R_{ij}^{(0)}\\
 &\le 2NG+2N\sqrt N B\sqrt z ,\\
 \sum_{i<j}\norm{b_i-b_j}^2&\le Nz .
\end{align*}
The first bound uses Eq.~\eqref{econtrol} for the separate errors and Eq.~\eqref{G} for the second endpoints. Controlling only the sum of the $e_j$ would allow cancellations between sites.

At most $\lfloor N^2/4\rfloor$ pairs have opposite occupations in any binary string. Thus $\sum_{i<j}\overline Q_{ij}\ge MI$ with $M=\binom N2-\lfloor N^2/4\rfloor>0$. Expand the positive terms of Eq.~\eqref{pairid} around $b_1$. Their sum is at least $2MB^2-2(N-1)\sqrt N B\sqrt z$, as each $w_i$ occurs $N-1$ times. Combining these estimates yields
\begin{align*}
 2MB^2&\le2C_{{\rm ex},k}+N(s+2)G+2(2N-1)\sqrt{Ns}\,B\sqrt G .
\end{align*}
The term of order $\sqrt G$ now carries a factor $B$. Completing the square absorbs $MB^2$ on the left and leaves a term linear in $G$, giving
\begin{equation}\label{quadratic}
 B^2\le u_0G+v_0C_{{\rm ex},k},
\end{equation}
where $u_0=N(s+2)/M+(2N-1)^2Ns/M^2$ and $v_0=2/M$. Retaining the sign of $C_{{\rm ex},k}$ will allow us to combine the scores in Eq.~\eqref{compressed}. For $n\ge4$ we can now go directly to Sec.~\ref{sub:G5}.
\subsection{Comparison of the two excitation paths for three qubits}\label{sub:G4}

For $n=3$ there is only one pair outside site 1, and the two occupations can be opposite on every run. Thus $M=0$. At $k=1$ the string $010$ with $D_1=X_2=X_3=1$ passes Eq.~\eqref{data} at equality and also gives $\av{X_2X_3-Q_{23}}=0$. We compare the response when site 1 is empty with its response when it carries the excitation, using
\begin{equation}\label{three}
 \widehat C_{\rm ex}=\frac{I+Z_1}{2}\frac{X_R}{2}
                    -sA\frac{2I+Z_R}{2}.
\end{equation}
Equation~\eqref{three} is written for $k=1$. For $k=2$ reverse every output sign first. This maps $K$ to $3-K$ and preserves $V,\Delta$ with the new target weight. Conjugation by $\sy$ at every site reverses both ideal observables and interchanges the two target states up to phase. We may thus work at $k=1$.

Write $\phi=u+v_2+v_3$ according to whether site 1, 2, or 3 carries the excitation. Each of the two exchanges compares $u$ with one $v_j$. Accordingly, the weight $(2I+Z_R)/2$ in Eq.~\eqref{three} counts $u$ twice and each $v_j$ once. The two comparisons will control the terms linear in $L_1$ that would otherwise cost an extra square root. Since $d-rI=P_1^1$ on this sector, Eq.~\eqref{G} implies
\[
 \norm{L_1u}^2+\tfrac12\sum_{j=2,3}\norm{L_ju}^2\le G,
 \qquad z\le2G,\quad R_{23}^{(0)}\le2G.
\]
For $\{i,j\}=\{2,3\}$ put $H_j=L_1+(L_j-L_i)/2$. On $v_j$, this is $B_1-(B_2+B_3)/2$. Thus
\begin{align*}
 \norm{H_jv_j}&\le\sqrt{z/2}\le\sqrt G,\qquad
 \norm{H_ju}\le2\sqrt G,\\
 \norm{F_1v_j-F_ju}&=\norm{Q_i e_j}\le\sqrt{2G}.
\end{align*}
The bound on $H_ju$ uses $\norm{L_1u}\le\sqrt G$ and $\norm{(L_j-L_i)u}/2\le\sqrt G$. In the second line $Q_i$ selects the common two-excitation endpoint of the flips, removing their component on $000$.

The vectors $v_j$ and $u$ occupy different strings. To compare the expectations of $H_j$ on them, first flip each to the same two-excitation endpoint. With $p=F_1v_j$ and $q=F_ju$, commutation gives
\begin{align*}
 \abs{\av{H_j}_p-\av{H_j}_q}
 &\le\norm{p-q}(\norm{H_jp}+\norm{H_jq})\\
 &\le 3\sqrt2 G .
\end{align*}
Returning from $p,q$ to $v_j,u$ costs at most
$\norm{L_1v_j}\norm{H_jv_j}+\norm{L_ju}\norm{H_ju}$, by $F_l^2=I-L_l^2$. It follows that
\[
 \abs{\av{H_j}_{v_j}-\av{H_j}_u}\le5\sqrt2 G+B\sqrt G.
\]
Now $H_2+H_3=2L_1$. On the fixed sector, $sA_\parallel=TZ_1 L_1=Z_1(L_1-\eta T L_1^2)$ by Eq.~\eqref{TL}. Substitution into Eq.~\eqref{three} gives
\begin{align}
 C_{{\rm ex},k}
 &=\eta\left(\sum_{j=2,3}\tn{L_1v_j}^2-2\tn{L_1u}^2\right)\nonumber\\
 &\quad-\sum_{j=2,3}\left(\av{H_j}_{v_j}-\av{H_j}_u\right).
 \label{threeid}
\end{align}
The minus sign in the first line comes from $Z_1u=-u$. Use $\norm{L_1u}^2\le G$ and $T\le I/(1-\eta)$. Writing $p_0=\eta\tau>0$, we obtain
\begin{align*}
 p_0 B^2&\le C_{{\rm ex},k}+2B\sqrt G
 +\left(10\sqrt2+p_0+\frac{2\eta}{1-\eta}\right)G .
\end{align*}
This proves Eq.~\eqref{quadratic} also for $n=3$, with $v_0=2/p_0$ and $u_0=v_0(10\sqrt2+p_0+2\eta/(1-\eta))+4/p_0^2$.

\subsection{Fidelity bound from the exchange comparison}\label{sub:G5}

Both the pair argument for $n\ge4$ and the two paths for $n=3$ give Eq.~\eqref{quadratic}. Set $c_1=2+3ru_0$ and $c_2=3rv_0$. From Eqs.~\eqref{bridge} and~\eqref{quadratic}, $2E(\phi)\le c_1G+c_2 C_{{\rm ex},k}$. In particular,
\begin{align}
 1-\Fopt&\le V/4+\frac{c_1}{2\tau}
             \left(\Delta+\norm{\whD}\sqrt V\right)\nonumber\\
 &\quad+\frac{c_2}2\left(\Cex+\norm{\widehat C_{\rm ex}}\sqrt V\right).
 \label{fastupper}
\end{align}
This gives the upper bound in Eq.~\eqref{fast}. All operator norms here are bounded in terms of $n,k,s$ by the triangle inequality. At zero error either comparison gives $E=0$. The unit-weight form of Eq.~\eqref{control} forces every $b_i$ to vanish. The state and measurement conclusions then follow as in the text. For $n=2$ the threshold is $a=0$ and even $C=0$ allows the product strategy.

\subsection{A modified second score at the threshold}\label{sub:G6}

It is essential here that Eq.~\eqref{quadratic} retains the sign of $C_{{\rm ex},k}$. Using $\tau G\le\Delta_k$, we obtain a bound in which only one linear combination of the two responses appears,
\[
 2E(\phi)\le(c_1/\tau)\Delta_k+c_2 C_{{\rm ex},k}.
\]
We can therefore replace the second score by $S$ defined through
\begin{equation}\label{compressed}
 \lambda_0=\frac{\tau c_2}{c_1},\qquad
 S=\Delta+\lambda_0\Cex,\qquad
 S_k\ge\frac{2\tau}{c_1}E(\phi).
\end{equation}
For $V=S=0$ we have $E=0$, which certifies both the state and effects as above. For general $V$ use Eq.~\eqref{off} directly on $\widehat S=\whD+\lambda_0\widehat C_{\rm ex}$ to obtain
\begin{equation}\label{compressedupper}
 1-\Fopt\le\frac V4+\frac{c_1}{2\tau}
       \big(S+\norm{\widehat S}\sqrt V\big).
\end{equation}
If $V>0$, the observed $S$ may be negative. For $h=n-r$ one may use
$\norm{\whD}\le 2[h+(s+a)N(1+ah)]$ and
$\norm{\widehat C_{\rm ex}}\le 2\binom N2$ for $n\ge4$, or $1+2s(s+a)$ for $n=3$. For $n\ge4$, the new score also uses the second moment of $X_R$. Indeed Eq.~\eqref{score} becomes
\[
 \Cex=\frac{\mathbb E_{11}[X_R^2]-N}{2}
       -\frac{N^2-\mathbb E_{00}[Z_R^2]}4 ,
\]
where the squares are taken on the recorded sums. We prove optimality with separate tolerances for $V$ and $S$ in Appendix~\ref{app:opt}.

\subsection{Extension below the original threshold}\label{sub:G7}

To continue the modified test below $\SC$, freeze the coefficient of the cross term in $G$ at $2/\SC$ and vary the target $s$. Equation~\eqref{G} then holds with $z/\SC$. The geometric estimates in Eq.~\eqref{quadratic} use $\SC$ in place of $s$, with the actual $\eta,\tau$ retained in the three-qubit calculation. Let $G_T$ be the same expression as $G$ with all inner products weighted by $T$. We still have $G_T\ge\tau G$, whereas the measured score on the sector now differs from $G_T$ by
\[
 \Delta_k=G_T-2(1/s-1/\SC)\sum_j\re\bra{b_1}T\ket{b_j}.
\]
Since $2\sum_j\re\bra{b_1}T\ket{b_j}\le\SC\E(\phi)$ and $\E(\phi)\le2E(\phi)/(1-\eta)$, for $1<s\le\SC$ we obtain
\begin{equation}\label{interval}
 \Delta_k+\frac{\tau c_2}{c_1} C_{{\rm ex},k}
 \ge2\left(\frac{\tau}{c_1}-\frac{\SC/s-1}{1-\eta}\right)E(\phi).
\end{equation}
The coefficient stays positive on a nonempty interval by continuity. Throughout that interval $V=S=0$ again forces $E(\phi)=0$ and hence self-tests the state and effects. This argument gives a sufficient interval. The limiting angle for the full data remains open.

\section{Optimal fidelity bounds and the single-score obstruction}\label{app:opt}

There are two ways a double flip can contribute to a measured moment. It can exchange an excitation within the target sector or connect that sector to another one. By balancing the two contributions we can preserve every measured moment to first order, or any one linear score exactly.

The key is a family of states with a separable component. Its weight gives a lower bound on the loss for every local extraction. We use this family first for the full table, then for individual scores, and finally for two specified noise tables.

\subsection{Fidelity loss under errors in the full table}\label{sub:H1}

Let $\M$ consist of the unconditional correlators listed in Eq.~\eqref{eq:M}, with ideal values $\M_{\id}$. The supremum in Eq.~\eqref{rate} is over quantum realizations with $\norm{\M-\M_{\id}}_\infty\le\ea$. Both the state and the measurements can vary. This differs from allowing errors in known reduced density matrices~\cite{Yu2026Marginals}.

By Eqs.~\eqref{eq:vs} and~\eqref{eq:expanded},
\begin{align*}
 V&\le(2n\abs m+nN)\ea,\\
 \abs\Delta&\le[\abs m+(s+a)N\{a(\abs m+n)+2\}]\ea .
\end{align*}
Likewise $\abs{\Cex}\le\tfrac32\binom N2\ea$ for $n\ge4$ and $\abs{\Cex}\le[1+2s(s+a)]\ea$ for $n=3$. Thus Eqs.~\eqref{bound} and~\eqref{fastupper} give the upper bound in Eq.~\eqref{rate} for $s>\SC$ and $s=\SC$, respectively. If $V=0$ they give $O(\ea)$.

For the converse we need to bound even the best local extraction. We will exhibit realizations with a fully separable component of weight $q$. Local channels preserve separability. Across a single-site cut the squared Schmidt coefficients of $\Dk$ are $k/n$ and $(n-k)/n$. The overlap probability of a separable state is therefore at most $1-r/n$, giving
\begin{equation}\label{sep}
 1-\Fopt\ge rq/n .
\end{equation}
This also holds when different branches use different measurements. A classical flag copied to all parties and fixed block-diagonal POVMs realize the mixture, and Eq.~\eqref{sep} allows the extraction to read the flags.

\subsection{Cancellation between dephasing and coherence across sectors}\label{sub:H2}

The double flip in Fig.~\ref{fig:exchange}(b) has two effects. Within a fixed sector, $\sx\otimes\sx$ and $\sy\otimes\sy$ both exchange $01$ and $10$. Between sectors their matrix elements for $00\leftrightarrow11$ have opposite signs. Only the first transverse correlation enters the data. We can therefore offset a reduction in the exchange signal by adding a pair amplitude.

Take $\ket D=\Dk$ and choose $\ell=k+2$ or $k-2$ in $[0,n]$. Such a choice always exists for $n\ge3$. Let $\ket{D'}=\ket{D_n^\ell}$, $\rho_k=\ket D\bra D$, $\rho_\ell=\ket{D'}\bra{D'}$, and let $\tau_k$ denote $\rho_k$ fully dephased in the occupation basis. For each $i\ne j$,
\begin{equation}\label{g}
 g=\bra{D'}\sx^{(i)}\sx^{(j)}\ket D
 =\frac{\binom{n-2}{\min(k,\ell)}}{\sqrt{\binom nk\binom n\ell}}>0 .
\end{equation}
The numerator counts strings in the lower sector with neither site occupied. With $c=2k(n-k)/(nN)$, set
\begin{align}
 J&=\ket D\bra{D'}+\ket{D'}\bra D+\gamma(\tau_k-\rho_k),
 &\gamma&=2g/c .\label{J}
\end{align}
For fixed ideal measurements, extend the moment map $\M$ linearly to Hermitian operators. Then $\M(J)=0$. Indeed, $J$ has zero diagonal in the occupation basis, and a single flip changes parity. For every $\sx\otimes\sx$ pair the two terms contribute $2g$ and $-\gamma c$. Their cancellation persists in the linear combinations involving $D_1$. In contrast, $\operatorname{Tr}(J\sigma_y^{(i)}\sigma_y^{(j)})=-4g$.

To realize this direction with positive states, let $\ket{u_t}=\ket D+t\ket{D'}$ and introduce two independent parameters, the amplitude $t>0$ and an unnormalized dephased weight $w\ge0$. Set
\begin{equation}\label{pair}
 \omega(t,w)=\frac{\ket{u_t}\bra{u_t}+w\tau_k}{1+t^2+w},\qquad \rho_t=\omega(t,\gamma t).
\end{equation}
Expanding the numerator and using $\M(J)=0$ gives the exact identity
\begin{align*}
 & (1+t^2+w)\big[\M(\omega(t,w))-\M(\rho_k)\big]\\
 &\quad= (w-\gamma t)\big[\M(\tau_k)-\M(\rho_k)\big]\\
 &\qquad+t^2\big[\M(\rho_\ell)-\M(\rho_k)\big].
\end{align*}
For $w=\gamma t$ the first term vanishes simultaneously for all entries. Every moment changes by at most $2t^2$, while Eq.~\eqref{sep} gives
\[
 1-\Fopt(\rho_t)\ge\frac{r\gamma t}{n(1+\gamma t+t^2)} .
\]
Taking $t=\sqrt{\ea/2}$ proves the matching lower bound in Eq.~\eqref{rate}. Under the additional constraint $V=0$, the mixture $(1-\ea/2)\rho_k+(\ea/2)\tau_k$ gives a linear lower bound. These exponents concern the loss of overlap probability. They do not establish optimal rates for any measurement distance.

\subsection{Why one linear score cannot suffice}\label{sec:onescore}

For a single score we can use the freedom in $w$ to cancel the quadratic term as well. Let $B$ be any real affine functional of the entries in Eq.~\eqref{eq:M}, shifted to vanish on $\rho_k$. With the ideal measurements fixed, write $B(\rho)=\operatorname{Tr}(\widehat B\rho)$ and set $b=B(\tau_k)$, $b'=B(\rho_\ell)$. The identity above gives
\[
 (1+t^2+w)B(\omega(t,w))=(w-\gamma t)b+t^2 b'.
\]
If $b=0$, the separable state $\tau_k$ already passes. Otherwise take
\begin{equation}\label{one}
 w_t=\gamma t-t^2 b'/b,\qquad \omega_t=\omega(t,w_t).
\end{equation}
For sufficiently small $t>0$ we have $w_t\ge\gamma t/2$. Thus $B(\omega_t)=0$ exactly, but the separable fraction excludes perfect extraction by Eq.~\eqref{sep}. This argument imposes just one score. Requiring $V=0$ separately would exclude $\omega_t$.

If the ideal realization maximizes a Bell functional on this table, the derivative along $\ket{u_t}/\sqrt{1+t^2}$ must vanish at $t=0$, since either sign of $t$ is allowed on this pure branch. The derivative is $-\gamma b$, so $\tau_k$ itself attains the maximum. Other functionals may witness nonlocality. For related distinctions between self-testing and exposed points see Refs.~\cite{Goh2018,Chen2023}. The argument concerns the specified ideal data and does not cover other measurement directions or higher-order correlations.

Sections~\ref{sub:H4}--\ref{sub:H6} treat independent errors in the scores. Readers interested in exact noise tables can pass directly from Sec.~\ref{sub:H2} to Sec.~\ref{app:noise}.

\subsection{Independent tolerances on the two scores}\label{sub:H4}

The preceding construction keeps one score exact at the cost of a small population outside the target sector. We can now separate the effect of this population from an error in the exchange score. Use $S$ from Eq.~\eqref{compressed} at $s=\SC$, and put $S=\Delta$ for $s>\SC$. For fixed $n,k,s$ and sufficiently small nonnegative $v,u$,
\begin{equation}\label{twoscores}
 \sup_{V\le v,\ \abs S\le u}(1-\Fopt)
          =\Theta_{n,k,s}(\sqrt v+u).
\end{equation}
The upper bounds are Eqs.~\eqref{compressedupper} and~\eqref{bound}. For the lower bound, take $B=S$ in Eq.~\eqref{one}. Here $b\ne0$, since otherwise $\tau_k$ would pass both exact conditions. We have $S(\omega_t)=0$ and, since $\abs{\ell-k}=2$,
\[
 V(\omega_t)=\frac{16t^2}{1+t^2+w_t},\quad
 1-\Fopt(\omega_t)\ge\frac{r w_t}{n(1+t^2+w_t)} .
\]
Taking $t=\sqrt v/4$ gives the square-root term even for $u=0$. For the contribution from $u$, the mixture $(1-q)\rho_k+q\tau_k$ with $q=u/\abs b$ has $V=0$ and $\abs S=u$. Its loss is at least $rq/n$. The larger of the two lower bounds is at least half their sum. At the threshold, setting $S=0$ still allows cancellation between $\Delta$ and $\Cex$. Separate bounds on the three scores require different constructions. In the next two subsections we hold two scores exactly at zero and vary the third.

\subsection{Critical tilt with the mean response comparison}\label{sub:H5}

We first establish the slower rate in Eq.~\eqref{slow}. A small rotation of $D_1$ changes $C$ to first order but $\Delta$ only to second order. This allows a separable component of first order in the angle. An amplitude in the neighboring sector of the same parity can then cancel the remaining exchange error. A branch with $K=k$, $d=r$, and fixed signs $D_1=X_j=Z_1$ has
\[
 V=\Delta=0,\qquad C=s(s-a)-1=-a(s-a).
\]
Write $c_-=a(s-a)>0$. Giving the product branch weight $q=w/c_-$ and the ideal realization weight $1-q$ gives the term linear in $w$ in Eq.~\eqref{slow}.

To vary $\Delta$ alone, rotate the second setting at site 1 toward $Z$ by a small angle $x>0$ on the entangled branch. Leave all other measurements ideal. Put
\begin{align*}
 f&=\cos x-a\sin x,\qquad \beta=\sin x+a(\cos x-1),\\
 D_1(x)&=[f\sx+(a+\beta)\sz]/s .
\end{align*}
This is a reflection and $A=f\sx+\beta\sz$. For state $\ket D$, the rotated branch has $V=0$, $C_+=s\beta$ and
\[
 \Delta/2=\mu(1-f-a\beta)=\mu s^2(1-\cos x)=:u .
\]
Give the fixed-sign product branch probability $q=C_+/(C_++c_-)$. This cancels $C$ exactly, with $q=\Theta(x)$ and $\Delta=2(1-q)u=\Theta(x^2)$. Choosing $x$ a sufficiently small constant times $\sqrt\delta$ gives the required loss by Eq.~\eqref{sep}.

Finally, to vary $V$ alone, use the same rotation but change the entangled branch to $\ket{u_y}/\sqrt{1+y^2}$. Set $Z_*=Nfg$ and $H=\av{\whD(x)}_{D'}/2$, where the score uses the rotated setting. Only the double flip in $AX_R$ connects the two sectors. Hence
\begin{align}
 (1+y^2)\Delta/2&=u-2Z_*y+Hy^2,\nonumber\\
 y&=\frac{u}{Z_*+\sqrt{Z_*^2-Hu}}
 \sim\frac{\mu s^2}{4Ng}\,x^2 .\label{cancel}
\end{align}
The indicated root sets $\Delta$ to zero, including when $H=0$. For sufficiently small $x$ the denominator is positive since $Z_*\to Ng>0$ and $H$ is bounded. As $\widehat C$ changes at most one excitation,
\[
 C_+=s\beta\,\frac{1+y^2[1+2(\ell-k)(n-2\ell)/n]}{1+y^2}
 \sim sx .
\]
Use the same mixing rule with this value of $C_+$. The resulting realization has
\[
 C=\Delta=0,\qquad V=\frac{16(1-q)y^2}{1+y^2}=\Theta(x^4).
\]
Its product weight is $\Theta(x)$, giving the $v^{1/4}$ term. The largest of the three lower bounds is at least one third of their sum, so the rates hold for arbitrary ratios of the tolerances. This last construction has $\abs{\av{X_j}}=q$ and cannot give the same exponent for the full table of correlators.

\subsection{Critical tilt with the exchange comparison}\label{sub:H6}

For $\Cex$ the upper bound of Appendix~\ref{app:critical} excludes the fourth-root loss. To attain Eq.~\eqref{fast} we can vary $w$ or $\delta$ by classical mixing. Varying $v$ alone will require the cancellation in Eq.~\eqref{J}.

The same product branch as above has $\Cex=\binom N2-r(N-r)>0$ for $n\ge4$, and $\Cex=1-\tau>0$ for $n=3$. Mixing a weight proportional to $w$ with the ideal realization gives the term linear in $w$.

With ideal measurements the dephased state $\tau_k$ gives $V=0$ and $\Delta=2\mu$. For $n\ge4$ it gives $\Cex=-\binom N2c$. Form a fixed mixture with the product branch to cancel $\Cex$. For $n=3$, $\tau_k$ already has $\Cex=0$. In either case mix a weight proportional to $\delta$ of the resulting separable realization with the ideal one to vary $\Delta$ alone.

To vary $V$ alone we must cancel the residual $t^2\Delta_\ell$ in the numerator for $\rho_t$ in Eq.~\eqref{pair}, with $\Delta_\ell=\av{\whD}_{D'}$. Normalize only at the end. For $n=3$ replace the weight $\gamma t$ by $\gamma t-t^2\Delta_\ell/(2\mu)$, positive for small $t$. Equation~\eqref{three} has zero expectation on both branches by parity. The change in dephased weight cancels $\Delta$.

For $n\ge4$ let $\ket P=\sx^{(1)}\sz^{(1)}\ket D$. This state has the opposite excitation parity from $\ket{u_t}$ and the same reduced state as $\ket D$ on sites $2,\ldots,n$. In the numerator for $\rho_t$ replace $\ket{u_t}$ by $\ket{u_t}+b\ket P$. The expectation of $\widehat C_{\rm ex}$ stays zero. It vanishes on $\ket{D'}$ and $\ket P$. Equation~\eqref{J} cancels the linear change in $t$, and parity excludes interference with $\ket P$. The unnormalized $\Delta$ now equals
\[
 t^2\Delta_\ell+2b\,p_t+b^2\Delta_P,\qquad
 p_t=\re\bra P\whD\ket{u_t},\quad\Delta_P=\av{\whD}_P .
\]
Only $-2a\sx^{(1)}W$ contributes to $p_0=-2a\mu<0$. The small root
\[
 b=\frac{t^2\Delta_\ell}{-p_t+\sqrt{p_t^2-\Delta_Pt^2\Delta_\ell}}
 =O(t^2)
\]
therefore exists and cancels $\Delta$. For either construction the trace is $1+O(t)$, the separable weight is $\Theta(t)$, and the unnormalized $V$ is $16t^2$ or $16t^2+4b^2$, respectively. Taking $t$ sufficiently small in proportion to $\sqrt v$ and using Eq.~\eqref{sep} proves the last lower bound in Eq.~\eqref{fast}.

\subsection{Exact correlation tables for dephasing and white noise}\label{app:noise}

An error tolerance allows the underlying correlations to vary within a neighborhood. What if the entire table is known exactly? Consider the correlations of the ideal measurements on
\begin{align*}
 \rho_{\rm deph}(p)&=(1-p)\rho_k+p\tau_k,\\
 \rho_{\rm white}(p)&=(1-p)\rho_k+pI/2^n .
\end{align*}
Let $\mathcal L_\nu(p)$ be the supremum of $1-\Fopt$ over all realizations of the corresponding table. No noise model is imposed on these realizations. For fixed $n\ge3$, $k$, and $s\ge\SC$, as $p\downarrow0$,
\begin{equation}\label{noiserates}
 \mathcal L_{\rm deph}(p)=\Theta(p),\qquad
 \mathcal L_{\rm white}(p)=\Theta(\sqrt p).
\end{equation}
Dephasing preserves $K=k$ and gives $\Delta=2\mu p$. Each correlator changes by at most $2p$, so the fixed-sector upper bound above applies. The reference state itself has separable weight at least $p$.

White noise gives $V=(n+m^2)p$, $\Delta=np$, and a change of at most $p$ in each correlator. Equation~\eqref{rate} gives the upper bound. To reproduce these \emph{exact} data with a larger loss, take $t=\sqrt{p/2^{n+1}}$ and add $tJ$ to $\rho_{\rm white}(p)$. The new state has identical measured moments and decomposes as
\begin{align*}
 &\frac p{2^n}(I-\rho_\ell)+\gamma t\tau_k
 +\begin{pmatrix}1-p-\gamma t&t\\t&p/2^n\end{pmatrix}_{D,D'} .
\end{align*}
The matrix is positive for sufficiently small $p$ since $1-p-\gamma t\ge1/2$. Equation~\eqref{sep} proves the lower bound. Under the identity extraction both reference states have loss linear in $p$. The white-noise table admits the perturbed state because it contains population in the second sector. Dephasing alone enforces $V=0$ and excludes this mechanism.

\section{Certification at finite noise}\label{app:finite}

The exponent in Eq.~\eqref{rate} does not tell us how much fidelity a particular data set certifies. For example, take $\ket{D_4^2}$ at $a=2$. Even at a reference white-noise fraction $p=10^{-4}$, inserting $V=\Delta=4p$ into Eq.~\eqref{bound} yields no positive fidelity guarantee.
\begin{figure}[!htb]
 \centering
\begin{tikzpicture}[x=27.5cm,y=5.05cm,font=\footnotesize]
 \definecolor{rust}{RGB}{187,62,17}
 \definecolor{water}{RGB}{0,103,129}
 \foreach \y in {0.4,0.6,0.8,1.0}{
  \draw[black!18,line width=.28pt] (-.004,\y)--(.255,\y);
  \draw (-.006,\y)--(-.004,\y);
  \node[left,inner sep=2pt] at (-.006,\y) {$\y$};}
 \draw (-.004,1.025)--(-.004,.327)--(.255,.327);
 \foreach \x in {0,0.05,0.10,0.15,0.20,0.25}{
  \draw (\x,.327)--(\x,.312) node[below,inner sep=1.5pt] {$\x$};}
 \node at (.125,.162) {White-noise fraction $p$ (\%)};
 \node[rotate=90] at (-.045,.67) {Lower bound on $\Fout$};
 \draw[black!70,densely dotted] (-.004,.666667)--(.255,.666667);
 \node[black!75] at (.127,.632) {$2/3$};
 \draw[water,line width=.84pt] plot[mark=*,mark options={fill=white,solid,line width=.74pt},mark size=1.54pt] coordinates {
 (0,1)
 (0.000300,0.977725328464)
 (0.001000,0.961766364124)
 (0.003000,0.939303740774)
 (0.005000,0.926774514595)
 (0.010000,0.904687197055)
 (0.015000,0.888369674099)
 (0.020000,0.874960730930)
 (0.030000,0.852856385728)
 (0.040000,0.834477459491)
 (0.050000,0.818482291370)
 (0.060000,0.804182908992)
 (0.080000,0.779178507531)
 (0.100000,0.757563729362)
 (0.125000,0.733877253082)
 (0.150000,0.712903208908)
 (0.175000,0.693993850168)
 (0.200000,0.676726873872)
 (0.225000,0.660805612603)
 (0.250000,0.646014995142) };
 \draw[rust,dashed,line width=.84pt] plot[mark=square*,mark options={fill=white,solid,line width=.74pt},mark size=1.54pt] coordinates {
 (0,1)
 (0.000300,0.966537693643)
 (0.001000,0.939700241921)
 (0.003000,0.897746761111)
 (0.005000,0.869901771738)
 (0.010000,0.820872579997)
 (0.015000,0.785070324218)
 (0.020000,0.756071973967)
 (0.030000,0.709770818774)
 (0.040000,0.672931057655)
 (0.050000,0.642066232043)
 (0.060000,0.615397723783)
 (0.080000,0.570811825462)
 (0.100000,0.534319630279)
 (0.125000,0.496433282343)
 (0.150000,0.464683132099)
 (0.175000,0.437467208599)
 (0.200000,0.413756342180)
 (0.225000,0.392843723458)
 (0.250000,0.374222114025) };
 \node[water] at (.161,.884) {Six pair averages};
 \node[rust] at (.055,.455) {$V$ and $\Delta$ only};
\end{tikzpicture}
 \caption{Certified lower bounds on the fidelity of the local extraction in Eq.~\eqref{iso} for $\ket{D_4^2}$ at $a=2$. The fraction $p$ specifies the reference correlations. Squares use only $V=\Delta=4p$. Circles use six pair averages from the same inputs, which give the same bound as the full reference table by symmetry averaging. The horizontal line is the largest biseparable overlap. The ideal point follows from Theorem~\ref{th:exact}. Lines between markers guide the eye.}
 \label{fig:fidelity}
\end{figure}
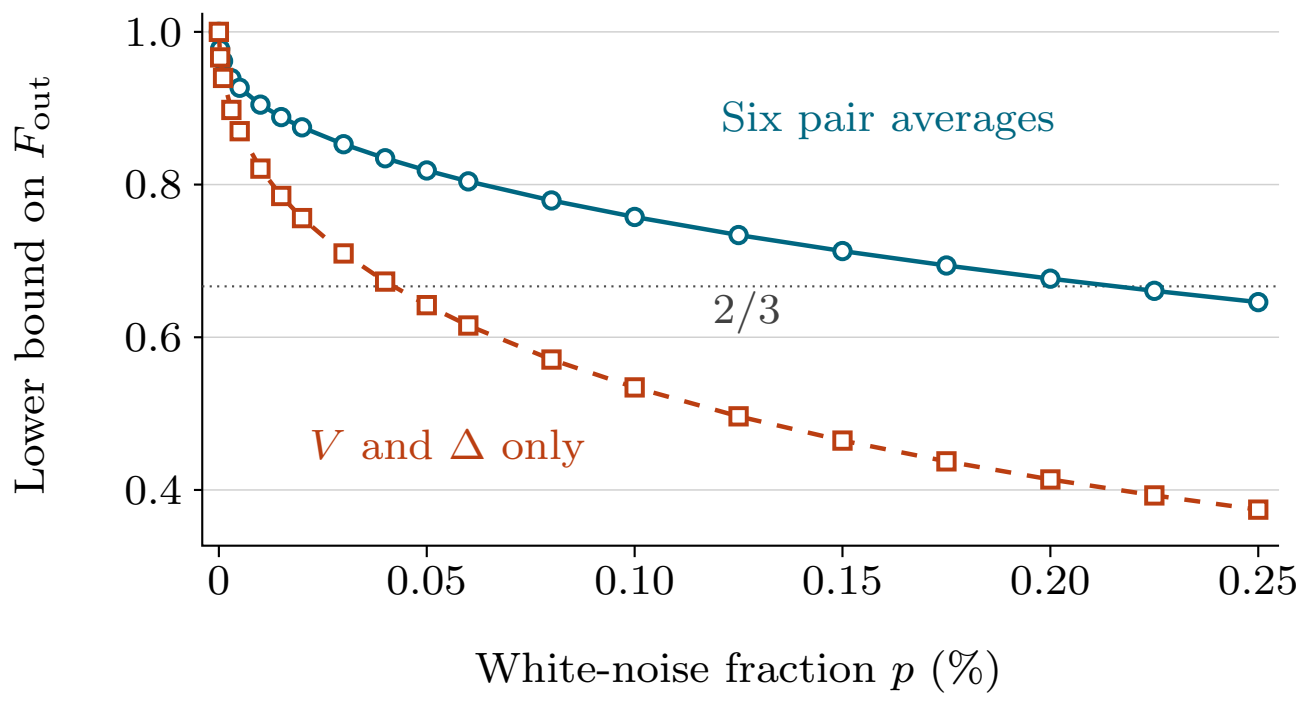

We bound the fidelity of the same extraction directly with a moment relaxation~\cite{NPA2007,NPA2008,Yang2014,Bancal2015}. At $p=10^{-4}$, the two numbers $V$ and $\Delta$ alone certify $\Fout\ge0.82087$. The six pair averages give $\Fout\ge0.90468$ (\fref{fig:fidelity}). These bounds hold for every realization consistent with the specified data. A gap between the bounds does not establish a gap between the optimal fidelities.

For comparison, the largest squared Schmidt coefficient of $\ket{D_4^2}$ is $1/2$ across a one-versus-three cut and $2/3$ across a two-versus-two cut. Hence a fidelity above $2/3$ certifies genuine four-party entanglement~\cite{Toth2007,GuhneToth2009}, since local extraction preserves biseparability. At $p=0.002$ the full data still certify $\Fout\ge0.6767$.

\subsection{Data and extraction fidelity}\label{sub:I1}

Fix $n=4$, $k=2$, $a=2$, and $s=\sqrt5$. For the squares we impose only $V=\Delta=4p$. For the circles we impose the entire list in Eq.~\eqref{eq:M}, multiplied by $1-p$. In particular, all means vanish. For distinct $j,\ell>1$ the remaining conditions are
\[
\begin{aligned}
 \av{Z_1 Z_j}=\av{Z_jZ_\ell}&=-(1-p)/3,\\
 \av{Z_1X_j}&=0,\qquad s\av{D_1Z_j}=-2(1-p)/3,\\
 s\av{D_1X_j}=\av{X_jX_\ell}&=2(1-p)/3 .
\end{aligned}
\]
These are constraints on expectation values. We do not assume white noise in the source or a dimension bound on the devices.

The inverse of $T$ in Eq.~\eqref{reflection} can be handled exactly. Put $L=\{Z_1,D_1\}/2$, $L'=\{Z_1,X_1\}/2$ and $W_0=T/s=sI-2L$. Thus $L^{\prime}$ is $L_1$ of Appendix~\ref{app:critical}. These operators commute with all the measurements. Substituting Eq.~\eqref{reflection} gives
\[
\begin{aligned}
 L'&=(sL-2I)W_0^{-1},\qquad W_0^{-1}=sI+2L',\\
 D_1W_0^{-1}&=X_1+[2I+(s-1)L']Z_1 .
\end{aligned}
\]
Thus, with the positive linear functional $f(O)=\av{W_0 O}$ on the measurement algebra, each expectation $\av O=f(W_0^{-1}O)$ of interest is a polynomial moment in $Z_i,X_i$. In particular $f(W_0^{-1})=1$. Contracting the output of Eq.~\eqref{iso} with $\ket{D_4^2}$ gives
\begin{equation}\label{eq:objective}
 \Fout=\frac16\sum_{|b|=|c|=2}
 f\!\left(W_0^{-1}\prod_{i=1}^4
 P_i^{b_i}X_i^{b_i\oplus c_i}P_i^{c_i}\right),
\end{equation}
where $b,c$ are bit strings and $\oplus$ is addition modulo two.

\subsection{Moment matrices and dual certificates}\label{sub:I2}

We form a moment matrix with entries $f(u^\dagger v)$. Positivity follows by applying $f$ to the product $Y^\dagger Y$ for any linear combination $Y$ of the words. Each word is a product of one local word per site, drawn from $I,Z,X,XZ,ZX,ZXZ$ at site 1 and $I,Z,X,XZ$ elsewhere, for a total of $6\cdot4^3=384$ words. We identify equal products using the reflection relations and commutation at distinct sites. Every realization is feasible, so minimizing Eq.~\eqref{eq:objective} over this relaxation gives a lower bound.

The objective and the constraint set for the reference data are invariant under permutations of sites 2 to 4, complex conjugation, and simultaneous reversal of all outcomes. The last operation sends $Z_i,X_i$ to $-Z_i,-X_i$. It complements both strings in Eq.~\eqref{eq:objective} and introduces an even number of minus signs. We can therefore average the matrix over these symmetries. Reducing the products $u^\dagger v$ and identifying their orbits under these symmetries leaves 184 real moments. On the $4^3$ words of the last three sites the symmetric and antisymmetric multiplicities are 20 and 4. The two-dimensional standard representation has multiplicity $(64-20-4)/2=20$. Site 1 supplies three words of each parity. Separating even and odd total parity therefore gives two sets of blocks of sizes $60,12,60$. In the standard representation one may take the line odd under exchange of two sites. The code forms all blocks by explicit linear combinations of the word vectors.

Let $y$ collect the real moments and write the objective as $c^\top y$, the linear constraints as $\mathsf A y=b$, and the blocks as $\mathcal G_i(y)\succeq0$. For a dual vector $z$ and rounded matrix factors $C_i$, define
\[
 e=c-\mathsf A^\top z-\sum_i \mathcal G_i^*(C_i C_i^\top).
\]
The adjoint is taken with the trace inner product. For any physical realization, every word is unitary, so each moment satisfies $\abs{y_j}\le f(I)\le s+2$. Since $c^\top y=z^\top b+\sum_i\operatorname{Tr}[C_i^\top\mathcal G_i(y)C_i]+e^\top y$, positivity gives
\begin{equation}\label{eq:certificate}
 \Fout\ge z^\top b-(s+2)\norm{e}_1 .
\end{equation}
The residual term accounts for rounding and imperfect dual feasibility. To check it, write each entry of $z$ and each factor as an integer divided by $10^{13}$. The components of $e$ then lie in $\mathbb Q(\sqrt5)$. The supplied code evaluates them using integer arithmetic and bounds their magnitudes using rational enclosures of $\sqrt5$. The penalty in Eq.~\eqref{eq:certificate} is below $2\times10^{-8}$ for all 46 certificates for the two conditions and all 50 for the full data.

Each certificate gives an affine lower bound in $p$ because only $b$ depends on the reference data. At each nonzero noise level we use the largest applicable lower bound, rounded down. The full data also imply the two conditions, so certificates for the latter apply to both cases.

\subsection{Permutation averages and error tolerances}\label{sub:I3}

The circles in \fref{fig:fidelity} can be certified from six averages alone. For a pair involving site 1 average over $j=2,3,4$, and otherwise over $2\le j<\ell\le4$. In the order used by the code, write
\[
\begin{aligned}
 (x_1,x_2,x_3)&=\left(\overline{\av{Z_1Z_j}},\,\overline{\av{Z_jZ_\ell}},\,\overline{\av{Z_1X_j}}\right),\\
 (x_4,x_5,x_6)&=\left(\overline{\av{D_1Z_j}},\,\overline{\av{D_1X_j}},\,\overline{\av{X_jX_\ell}}\right).
 \end{aligned}
\]
All six averages can be obtained from the outcome at site 1 and the sum of the other outcomes. In particular, $x_2=(\mathbb E_{00}[Z_R^2]-3)/6$ and $x_6=(\mathbb E_{11}[X_R^2]-3)/6$. The two conditions used for the squares follow from
\[
 \begin{aligned}
 V&=4+6(x_1+x_2),\\
 \Delta&=4+24(sx_4-2x_1)-6(sx_5-2x_3).
 \end{aligned}
\]

Permutation averaging over sites 2 to 4 leaves the extraction fidelity unchanged and replaces each pair correlator by its class mean. Simultaneous outcome reversal, averaged with the original realization, sets all one-body means to zero without changing any pair correlator or the fidelity. Hence the same bound holds for arbitrary individual means and pair values with these six averages. These symmetries are used only in the proof.

With $(\gamma_1,\ldots,\gamma_6)=(1,1,1,s,s,1)$, the right-hand side in Eq.~\eqref{eq:certificate} uses $b=(1,\gamma_1 x_1,\ldots,\gamma_6 x_6)^\top$. Suppose $\abs{x_\alpha-\hat x_\alpha}\le\delta_\alpha$ and form $\hat b$ from the central values $\hat x$. Numbering the normalization component of $z$ by 0, we obtain
\begin{equation}\label{eq:tolerance}
 \Fout\ge z^\top\hat b-(s+2)\norm e_1
       -\sum_{\alpha=1}^6\abs{z_\alpha}\gamma_\alpha\delta_\alpha .
\end{equation}
For example, if all six \emph{unscaled} averages lie within $10^{-5}$ of the reference values at $p=0.002$, the supplied certificates give $\Fout\ge0.6746>2/3$. The six errors may have different signs. This statement bounds the fidelity given the underlying expectation values. An application to finite samples would require simultaneous confidence intervals for the six averages.

\end{document}